\pdfoutput=1
\documentclass[a4paper,11pt]{article}

\usepackage{jheppub} %

\usepackage[T1]{fontenc}
\usepackage{mathptmx}
\usepackage[scaled=.92]{helvet}
\usepackage{courier}
\input{glyphtounicode}
\usepackage[utf8]{inputenc}
\usepackage{amssymb}
\usepackage{amsmath}
\usepackage{amsfonts}
\usepackage{graphicx}
\usepackage{color}
\usepackage{xspace}
\usepackage{comment}
\usepackage{hyperref}
\usepackage{placeins}
\usepackage{afterpage}
\usepackage{slashed}
\usepackage{enumerate}
\usepackage{enumitem}
\usepackage{caption}
\usepackage{subfigure}
\usepackage{float}

\usepackage{verbatim}
\usepackage{multirow,rotating}
\usepackage{longtable}
\usepackage{booktabs}
\usepackage[dvipsnames]{xcolor}
\usepackage{indentfirst}

\usepackage{comment}

\newcommand{\GeV}{~\mathrm{GeV}}
\newcommand{\TeV}{~\mathrm{TeV}}
\newcommand{\fb}{~\mathrm{fb}}
\newcommand{\ifb}{~\mathrm{fb}^{-1}}
\newcommand{\Br}{\operatorname{Br}}
\newcommand{\rpre}{\sigma_{\mathrm{pre}}^{\mathrm{eff}}}
\newcommand{\es}[1]{\epsilon_{S,\mathrm{#1}}}
\newcommand{\esc}[1]{\epsilon^{\mathrm{cond}}_{S,\mathrm{#1}}}
\newcommand{\ebc}[1]{\epsilon^{\mathrm{cond}}_{B,\mathrm{#1}}}
\newcommand{\Mpp}{M_{pp}}
\newcommand{\Mrec}{M_{\rm rec}}
\newcommand{\MH}{M_H}
\newcommand{\MX}{M_X}
\newcommand{\CLs}{\mathrm{CL}_s}
\makeatletter
\def\@fpheader{} 
\makeatother

\title{
Resonance and Recoil Mass Reconstruction in
Proton-Tagged \textit{Z} plus Invisible Searches at the LHC
}

\author[a, 1]{Zhen Kuang\note{Corresponding author.}}
\author[a, 1]{, Ying-nan Mao}
\author[a, 1]{and Kechen Wang}
\affiliation[a]{Department of Physics, School of Physics and Mechanics, Wuhan University of Technology,\\430070 Wuhan, Hubei, China}
\emailAdd{zhen.kuang@whut.edu.cn}
\emailAdd{ynmao@whut.edu.cn}
\emailAdd{kechen.wang@whut.edu.cn}

\abstract{ 
We investigate proton-tagged searches for resonant $Z+$invisible production through exclusive photon fusion at the LHC, $pp\to p'(\gamma\gamma\to H\to ZX)p'$, with $Z\to\ell^+\ell^-$ ($\ell=e,\mu$) and $X\to\,$invisible. The two tagged protons and the dilepton system allow us to reconstruct both the resonance and recoil masses. We exploit the correlation between these observables using an elliptical signal region in the two-dimensional mass plane. At $\sqrt{s}=13$ TeV and an integrated luminosity of 14.7 fb$^{-1}$, we study 143 mass hypotheses with $M_H=500$--$1000$ GeV and $M_X=50$--$900$ GeV. We evaluate the sensitivity using an exact Poisson test with a local one-sided $2\sigma$ threshold and $50\%$ power, assuming known background yields normalized to the observed ATLAS event count. For a fixed reference signal template, the required on-shell-equivalent cross section times branching fractions ranges from $102$ to $965$ fb, with a median of $188$ fb. The median pointwise sensitivity gain over the best eligible recoil-mass window is $3.32$. The median gain over an idealized 19-bin recoil-mass spectrum is $1.76$ when both analyses require an Asimov significance of $Z_A=2$. The elliptical selection retains more preselected signal at all 143 mass hypotheses and reduces the nominal background yield at 104 of them. These results highlight the benefit of incorporating resonance-mass information into proton-tagged recoil-mass searches. 
}

\begin{document}
\maketitle

\section{Introduction}
\label{sec:introduction}

Searches for a leptonically decaying $Z$ and large missing
transverse momentum probe invisible final states in inclusive
proton--proton collisions~\cite{ATLAS:2021gcn,CMS:2020ulv}.
Such signatures can arise in extended
scalar sectors where a heavy scalar decays into a $Z$ boson
and a pseudoscalar mediator that subsequently decays into dark
matter particles~\cite{Bauer:2017ota,LHCDarkMatterWorkingGroup:2018ufk}.
Complementary search strategies exploit forward jets in
vector-boson fusion to probe dark matter and compressed slepton
spectra~\cite{Delannoy:2013ata,Dutta:2014jda}.
In inclusive collisions, the longitudinal momentum of the initial
partonic system is generally unknown, and the missing transverse
momentum alone does not determine the invariant mass of the
invisible system.
Mass information in semi-invisible cascades can be inferred from
kinematic endpoints~\cite{Dutta:2011kp,Dutta:2013sta}, while the
known initial state at lepton colliders enables recoil-mass
analyses in Higgs studies~\cite{Craig:2015wwr,Durieux:2017rsg}.
In elastic photon fusion at the LHC, the momentum losses of two
tagged protons constrain the initial-state four-momentum.
For a resonance decaying into a $Z$ boson and an invisible
system, the proton measurements, together with the dilepton
four-momentum, allow both the resonance and recoil masses to be
reconstructed (figure~\ref{fig:topology}).
The two reconstructed masses are correlated because they depend
on the same proton measurements.

Ultraperipheral collisions provide access to photon-induced
processes at the LHC.
We focus on elastic photon fusion in $pp$ collisions, a central
exclusive process in which both outgoing protons remain
intact~\cite{Schoeffel:2020svx,Albrow:2010yb}.
The production rate depends on the
elastic photon fluxes and the probability that the two colliding
protons undergo no additional inelastic interaction~\cite{Harland-Lang:2020veo}.
CMS--TOTEM and ATLAS have demonstrated central--forward kinematic
matching in proton-tagged dilepton production, with both
measurements including exclusive and single-dissociative
contributions~\cite{CMS:2018uvs,ATLAS:2020mve}.
ATLAS has searched for diphoton resonances using at least one
kinematically matched proton~\cite{ATLAS:2023zfc}, while
CMS--TOTEM has required the mass and rapidity reconstructed
from two opposite-side proton tags to match those of the
diphoton system~\cite{TOTEM:2023ewz}.
Double proton tagging has also been used in searches for
exclusive high-mass $WW$ and $ZZ$ production~\cite{CMS:2022dmc}.

Phenomenological applications of photon fusion include Higgs
production~\cite{dEnterria:2019jty}, tests of positivity bounds
from dilepton production~\cite{Gu:2023emi}, and searches for
photon-coupled spin-2 resonances~\cite{dEnterria:2023npy}.
Proton-tagged $Z\gamma$ production
has been studied as a probe of anomalous quartic gauge
couplings~\cite{Baldenegro:2017aen}.
In a complementary production channel, the $Z\gamma$ final
state has been explored in searches for heavy photophobic
axion-like particles produced in association with two jets
via electroweak interactions~\cite{Ding:2024djo,Ding:2025wvb}.
Heavy-ion ultraperipheral collisions also provide opportunities
to search for axion-like particles through their enhanced
photon luminosity~\cite{Knapen:2016moh}.
Theoretical developments include automated next-to-leading-order
calculations for photon-fusion processes~\cite{Shao:2025bma}
and QED corrections to muon- and tau-pair
production~\cite{Shao:2024dmk}.
Azimuthal observables in ultraperipheral heavy-ion collisions
have also been studied to test soft-photon
resummation~\cite{Shao:2023zge} and probe tau dipole
moments~\cite{Shao:2023bga}.

Forward proton tagging is particularly useful for studying
invisible and semi-invisible final states, as it provides
kinematic information that is unavailable in inclusive
collisions~\cite{Khoze:2010ba,Khoze:2017igg}.
Dark matter searches using tagged protons have been proposed
for exclusive photon fusion~\cite{Esmaili:2016enf} and
single-tag photon--quark scattering~\cite{Cho:2019fmt}.
A topology closely related to the
one considered here has been studied in exclusive photon
fusion, where a heavy scalar decays into a Higgs boson and
a dark matter candidate~\cite{Arroyo-Urena:2026wbg}.
Forward proton tagging has also been used to study mass
reconstruction in the pair production of particles with
semi-invisible decays~\cite{Harland-Lang:2011mlc}.
Other proposed applications include searches for
sleptons~\cite{Beresford:2018pbt,Harland-Lang:2018hmi},
nearly degenerate higgsinos~\cite{Zhou:2024fjf}, and anomalous
$\gamma\gamma t\bar{t}$ interactions~\cite{Baldenegro:2022kaa}.

ATLAS has searched for an invisible
system recoiling against a dilepton pair in events with two
tagged forward protons~\cite{ATLAS:2026roi}.
CMS--TOTEM has performed a similar missing-mass search using
a reconstructed $Z$ boson or photon~\cite{CMS:2023roj}.
We take the ATLAS search at $\sqrt{s}=13\TeV$ with an integrated
luminosity of $14.7\ifb$ as our experimental reference.
The ATLAS analysis searches for a resonance in the missing-mass spectrum without imposing a mass constraint on a hypothetical parent resonance.
For resonant production of the visible and invisible systems,
the reconstructed resonance mass provides an additional kinematic
constraint.
This motivates us to investigate the sensitivity gain from
combining the resonance and recoil mass information.

In this work, we investigate
resonant $H\to ZX$ production using an elliptical signal
region in the two-dimensional (2D) plane of the reconstructed
resonance and recoil masses.
We evaluate the sensitivity gain over the best eligible recoil-mass window using an exact local Poisson criterion, and over an idealized 19-bin recoil-mass spectrum using the Asimov criterion $Z_A=2$ for both analyses.
We quantify the contributions of signal retention and the required signal yield to the sensitivity gain.
For a fixed reference signal template, we express the required
signal rate as an on-shell-equivalent cross section times
branching fractions and derive a necessary resonance-width
condition for attaining this rate under the reference production
mechanism.
The published ATLAS exclusion limits are presented separately
as an experimental reference.

The remainder of this paper is organized
as follows. Section~\ref{sec:signal} describes the signal process
and kinematic reconstruction. Section~\ref{sec:background}
discusses the Standard Model backgrounds. Section~\ref{sec:analysis}
presents the two-dimensional mass analysis and statistical methods.
Section~\ref{sec:results} presents the sensitivity results and
their physical interpretation. We conclude in
section~\ref{sec:conclusions}. Additional technical details and
supplementary results are provided in the appendices.

\section{Signal process and kinematic reconstruction}
\label{sec:signal}

\begin{figure}[!tbp]
 \centering
 \includegraphics[width=.75\linewidth]{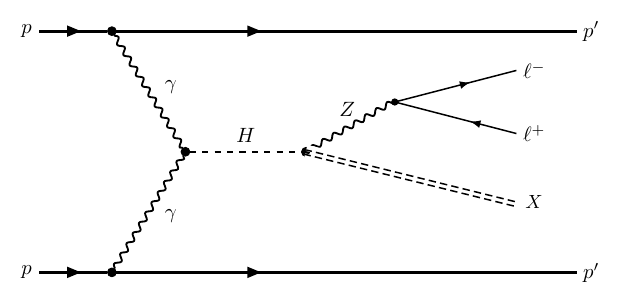}
 \caption{Exclusive photon fusion with both outgoing protons tagged. The resonance $H$ decays to $ZX$ with $Z\to\ell^+\ell^-$ ($\ell=e,\mu$) and $X\to\mathrm{inv}$. The symbols $p'$ denote the intact outgoing protons. The double dashed line represents the entire invisible system.}
 \label{fig:topology}
\end{figure}

\subsection{Topology and mass reconstruction}
\label{sec:kinematics}

We consider the exclusive process $pp\to p'(\gamma\gamma\to H\to ZX)p'$, followed by $Z\to\ell^+\ell^-$ ($\ell=e,\mu$) and $X\to\mathrm{inv}$, as illustrated in figure~\ref{fig:topology}. Both outgoing protons, denoted by $p'$, remain intact and are tagged. In the equivalent photon approximation~\cite{Budnev:1975poe,Piotrzkowski:2000rx,Shao:2022cly}, the incident protons emit quasi-real photons. The exclusive photon luminosity is obtained by combining the elastic photon fluxes with the probability of no additional inelastic interaction~\cite{Harland-Lang:2016qjy,Shao:2022cly}. 

We denote the masses of $H$ and $X$ by $\MH$ and $\MX$, respectively, and the corresponding reconstructed masses by $\Mpp$ and $\Mrec$. The invisible system may consist of several particles. If $X$ is on shell and all its decay products are invisible, their total invariant mass is $\MX$. The recoil mass thus probes the invariant mass of the entire invisible system rather than the individual masses of its constituents. A broad resonance or a continuum of invisible invariant masses would require a different signal template.

Let $\xi_\pm$ denote the fractional momentum losses of the protons travelling along the $\pm z$ directions. Neglecting the transverse momenta of the incident photons, the reconstructed photon-pair four-momentum $Q$, invariant mass $\Mpp$, and rapidity $y_{pp}$ are given by
\begin{equation}
 Q^\mu=\frac{\sqrt{s}}{2}(\xi_++\xi_-,0,0,\xi_+-\xi_-),
 \qquad \Mpp^2=s\xi_+\xi_-,\qquad
 y_{pp}=\tfrac12\ln(\xi_+/\xi_-).
 \label{eq:forward}
\end{equation}
Using the reconstructed dilepton four-momentum $P_{\ell\ell}$, the recoil mass is given by
\begin{equation}
 \Mrec^2=(Q-P_{\ell\ell})^2=\Mpp^2+m_{\ell\ell}^2-
 2\Mpp\sqrt{m_{\ell\ell}^2+(p_T^{\ell\ell})^2}\cosh(y_{\ell\ell}-y_{pp}).
 \label{eq:recoil}
\end{equation}
Here $m_{\ell\ell}$, $p_T^{\ell\ell}$ and $y_{\ell\ell}$ are the invariant mass, transverse momentum and rapidity of the reconstructed dilepton system, respectively. This follows the missing-mass construction in ref.~\cite{ATLAS:2026roi,CMS:2023roj}. In the ideal on-shell and collinear limit, with the visible four-momentum fully reconstructed, $\Mpp=\MH$ and $\Mrec=\MX$. Since uncertainties in the proton momentum losses affect both reconstructed masses, the signal distribution in the $(\Mpp,\Mrec)$ plane exhibits correlated smearing.

For the on-shell two-body decay, the $Z$ energy and momentum in the parent rest frame are
\begin{equation}
 E_Z^*=\frac{\MH^2+m_Z^2-\MX^2}{2\MH},\qquad
 |\mathbf p_Z^*|=\frac{\sqrt{\lambda(\MH^2,m_Z^2,\MX^2)}}{2\MH},
 \label{eq:Zrest}
\end{equation}
where $\lambda(a,b,c)=a^2+b^2+c^2-2ab-2ac-2bc$. As $\MX$ approaches the kinematic threshold $\MH-m_Z$, the momentum of the $Z$ in the parent rest frame tends to zero. The lepton selection efficiency also depends on the $Z$ polarization, decay angles and laboratory-frame boost.

Accidental proton tags associated with a central dilepton event may give a recoil mass consistent with the signal hypothesis without reproducing the resonance mass. A joint selection following the correlated signal distribution in the $(\Mpp,\Mrec)$ plane can therefore improve signal retention and background discrimination relative to a recoil-mass window alone.

\subsection{Benchmark signal model and simulation}
\label{sec:model}

For the benchmark signal model, we identify $H$ with a CP-even scalar $H_1$ and $X$ with a CP-odd scalar $A_x$, which decays into a pair of stable Dirac fermions $X_D\bar X_D$. In the on-shell decay, $\MX=M_{A_x}$.
The relevant broken-phase interactions are
\begin{equation}
 \mathcal L_{\rm int}=
 \frac{g_{H\gamma\gamma}}{4}H_1F_{\mu\nu}F^{\mu\nu}
 +g_Z Z_\mu(H_1\partial^\mu A_x-A_x\partial^\mu H_1)
 -iy A_x\bar X_D\gamma_5 X_D .
 \label{eq:lagrangian}
\end{equation}
In the on-shell decay $H_1\to ZA_x$, the $Z$ boson is longitudinally polarized in the $H_1$ rest frame.
A derivative coupling with the same Lorentz structure has also been considered for transitions between neutral scalars at muon colliders~\cite{Li:2025tng}.

We adopt the reference parameters $g_{H\gamma\gamma}=2\times10^{-4}~\GeV^{-1}$, $m_{X_D}=10~\GeV$, $y=0.1$, $\Br(H\to ZX)=0.5$ and $\Br(X\to\mathrm{inv})=1$. 
In this two-channel benchmark, $\Br(H\to ZX)=0.5$ fixes $g_Z$ at each mass point.
The input relative width $\Gamma_{H_1}/\MH$ ranges approximately from $1.0\times10^{-4}$ to $4.0\times10^{-4}$. The signal efficiencies are evaluated for this benchmark cascade, including its spin and polarization structure. 
Different production or decay mechanisms may yield different kinematics and selection efficiencies.

We consider 143 mass hypotheses with $\MH=500$--$1000\GeV$ and $\MX=50$--$900\GeV$ in $50\GeV$ steps, with $\MH>\MX+m_Z$.
For each hypothesis we use a sample of $10^5$ events with the reference branching fractions. The event-generation configuration specifies MadGraph5\_aMC@NLO (v3.4.0) interfaced with gamma-UPC~\cite{Alwall:2014hca,Shao:2022cly}, using the electric dipole form factor (EDFF) for the elastic photon flux of the proton. The simulation chain uses PYTHIA 8 for parton showering and hadronization, followed by Delphes for fast detector simulation~\cite{Sjostrand:2014zea,deFavereau:2013fsa}. 
The signal model is specified in the Universal FeynRules Output (UFO) format~\cite{Degrande:2011ua}.

For each mass hypothesis, the generated cascade cross section is extracted from the initialization block of the Les Houches Event (LHE) file~\cite{Alwall:2006yp}. The incoming photon four-momenta are obtained from the LHE records, while the reconstructed lepton kinematics are obtained from the LHCO analysis records~\cite{Ovyn:2009tx}.

\subsection{Event preselection and forward response}
\label{sec:selection}

We require an opposite-sign, same-flavour dilepton pair. Each electron must satisfy $p_T>18\GeV$ and $|\eta|<2.47$, while each muon must satisfy $p_T>15\GeV$ and $|\eta|<2.4$. The dilepton system is further required to satisfy $m_{\ell\ell}>50\GeV$ and $p_T^{\ell\ell}>20\GeV$. For the two tagged protons, we require $0.035\le\xi_\pm\le0.08$ at reconstruction level, together with $\Mrec^2>0$. 
The lepton kinematic requirements follow the fiducial selection,
and the proton momentum-loss interval follows the tight selection in the ATLAS analysis
~\cite{ATLAS:2026roi}. At $\sqrt{s}=13\TeV$, this interval corresponds to a reconstructed resonance-mass range of $455$--$1040\GeV$. For a given true resonance mass, the two-proton acceptance also depends on the parent rapidity and the forward detector response.

For the signal samples, the true proton momentum losses are inferred from the incident photon momenta. 
We apply an AFP-based geometric acceptance ~\cite{ATL-FWD-PUB-2024-001} and approximate the proton momentum-loss response by independent Gaussian smearing of the two proton arms, using the combined relative uncertainties as effective smearing widths.
The signal events are further weighted by a two-proton reconstruction factor of $0.92^2$ and channel-dependent track-veto factors of $0.504$ for the $ee$ channel and $0.506$ for the $\mu\mu$ channel, based on the measured AFP efficiency and ATLAS pile-up-based estimates~\cite{ATL-FWD-PUB-2024-001,ATLAS:2026roi}. The geometric acceptance and smearing prescriptions are detailed in appendix~\ref{app:response}.

\section{Standard Model backgrounds}
\label{sec:background}

Pile-up protons unrelated to the central interaction can accompany dilepton events from Drell--Yan production, top-quark processes, diboson production or photon fusion~\cite{ATLAS:2026roi}. 
Inspired by the ATLAS data-mixing procedure, we construct a simulation-based background model by pairing simulated central dilepton events with proton momentum losses independently sampled from the published distributions. For each selected central event, we make 100 forward-pairing attempts.
The final sample contains approximately $4.70\times10^6$ accepted pairings from $1.45\times10^5$ original central events. Pairings originating from the same central event are statistically correlated. The support of the background template and the effect of these correlations are examined in section~\ref{sec:regions} and appendix~\ref{app:background_variations}, respectively.

We first calibrate the central distributions of $p_T^{\ell\ell}$ and $m_{\ell\ell}$, followed by the marginal distributions of $\xi_+$, $\xi_-$ and $\Mrec$, to the corresponding preselection distributions in the ATLAS analysis 
~\cite{ATLAS:2026roi,hepdata.169548.v1}. We assume identical marginal $\xi$ distributions for the two proton arms, assigning half of the combined yield in each bin to each arm. 
The mass-dependent track-veto factor is estimated from the ratio of the expected background yields in ATLAS table~5 to those in table~4.
After applying these weights, we normalize the background model to the 86 observed events in ATLAS figure~13(d) over the range $0\le\Mrec<1000\GeV$~\cite{ATLAS:2026roi,hepdata.169548.v1}. The resulting recoil-mass distribution is shown in figure~\ref{fig:background}. Further details of the weighting and normalization procedures are given in appendix~\ref{app:response}.

Table~\ref{tab:background_samples} lists the central selection fractions and final weighted yields for the individual background processes. The nominal background model is dominated by $Z/\gamma^*+$jets production. Its process composition depends on the simulated samples and the weighting procedure. Since the calibration uses one-dimensional distributions, the correlations in the $(\Mpp,\Mrec)$ plane remain model dependent. 
The normalization assumes negligible signal contamination. Genuine exclusive contributions and process-dependent track-veto efficiencies may also affect the joint distribution~\cite{ATLAS:2026roi}.
We examine the sensitivity of our results to variations of the background model in section~\ref{sec:robustness_main}. A data-constrained joint background distribution would be needed for an experimental sensitivity estimate.
\begin{table}[!htbp]
 \centering
 \small
\caption{ The central selection fraction is the fraction of reconstructed events passing the opposite-sign, same-flavour and lepton-kinematic requirements, without imposing additional vertex, identification, impact-parameter or isolation requirements. The final background yields are obtained after forward-proton mixing, track-veto weighting and normalization, and are given for $0\le\Mrec<1000\GeV$ at $14.7\ifb$. }
 \label{tab:background_samples}
 \begin{tabular}{@{}ccc@{}}
  \toprule
  Central process & Central fraction [\%] & Final background yield \\
  \midrule
  $Z/\gamma^*+$jets & 20.5 & $85.3$ \\
  $t\bar t$ & 17.4 & $5.32\times10^{-1}$ \\
  $Wt$ & 20.1 & $8.17\times10^{-2}$ \\
  $WW$ & 15.1 & $6.95\times10^{-2}$ \\
  $WZ$ & 39.6 & $2.57\times10^{-2}$ \\
  $ZZ$ & 61.2 & $4.61\times10^{-3}$ \\
  $\gamma\gamma\to\ell^+\ell^-$ & 9.50 & $2.12\times10^{-2}$ \\
  $\gamma\gamma\to WW$ & 19.0 & $6.47\times10^{-5}$ \\
  \bottomrule
 \end{tabular}
\end{table}
\begin{figure}[!tbp]
 \centering
 \includegraphics[width=.91\linewidth]{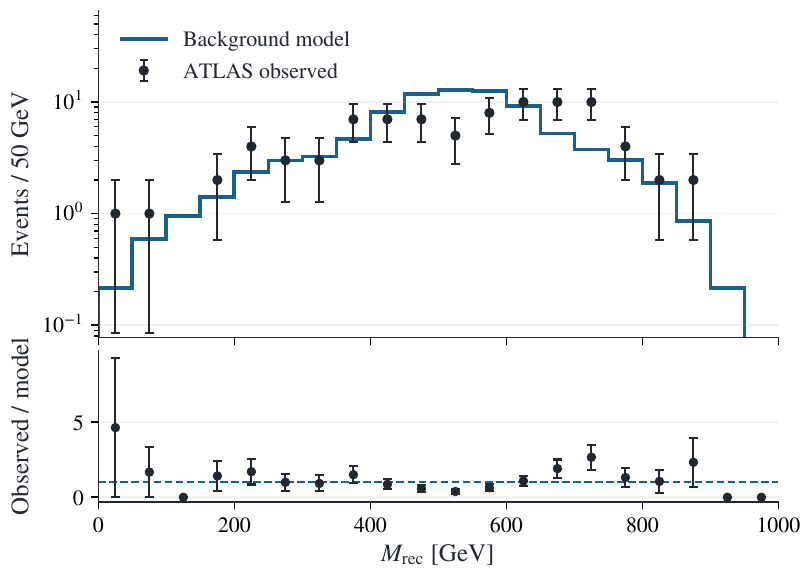}
 \caption{Recoil-mass distribution of the nominal background model compared with the observed distribution in ATLAS figure~13(d) at $13\TeV$ and $14.7\ifb$~\cite{ATLAS:2026roi,hepdata.169548.v1}. The background is normalized to 86 observed events over $0\le\Mrec<1000\GeV$. The upper panel shows the model and positive observed yields on a logarithmic scale, while the lower panel shows the ratio of observed to modelled yields for all 20 bins, with empty observed entries displayed as zero. The error bars $\sqrt{N_{\rm obs}}$ are illustrative.}
 \label{fig:background}
\end{figure}

\section{Two-dimensional mass analysis}
\label{sec:analysis}

\subsection{Signal region definitions}
\label{sec:regions}

Starting from the common preselection described in section~\ref{sec:selection}, we consider two signal selections: a one-dimensional (1D) recoil-mass window and a two-dimensional (2D) elliptical region in the reconstructed resonance--recoil mass plane.

For the 1D benchmark, we use the 19 non-overlapping recoil-mass windows defined in the ATLAS limit tables~\cite{ATLAS:2026roi,hepdata.169548.v1}: $[25,75)$, $[75,125)$, up to $[925,975)\GeV$. 
We retain the original set of eligible windows (see appendix~\ref{app:responses_regions}). Each eligible window has a positive background yield and signal efficiency, contains at least 12 distinct original central background events, and satisfies $N_{\rm eff}\geq12$ at both the mixed-pairing and original-event levels.
For background entries with weights $w_j$, the effective number of entries is defined as $N_{\rm eff}=(\sum_j w_j)^2/\sum_j w_j^2$. At the original-event level, the weights of all pairings within the window associated with the same central event are summed before evaluating $N_{\rm eff}$. For each mass hypothesis and statistical criterion, we select the eligible window that minimizes the required signal rate. Together, the 19 recoil-mass windows cover $98.9$--$100\%$ of the weighted preselected signal across the mass grid.

To exploit the correlation between the reconstructed resonance and recoil masses, we define an elliptical signal region for each mass hypothesis. For $\mathbf m=(\Mpp,\Mrec)$, the selection is given by
\begin{equation}
 D^2=(\mathbf m-\boldsymbol\mu)^\top C^{-1}(\mathbf m-\boldsymbol\mu)<R^2 .
 \label{eq:ellipse}
\end{equation}
The centre $\boldsymbol\mu$ is determined from the mode of the signal distribution estimated using kernel density estimation (KDE)~\cite{Silverman1986}. A fixed-centre Huber-weighted scatter matrix $C$ describes the spread and correlation of the reconstructed signal masses while reducing the influence of distribution tails~\cite{Huber1964Robust,Maronna1976}.
The eigenvectors of $C$ define the principal axes of the ellipse, and the corresponding semiaxis lengths are $R\sqrt{\lambda_1}$ and $R\sqrt{\lambda_2}$, where $\lambda_{1,2}$ are the eigenvalues of $C$. 
The radius $R$ is chosen from the scanned values to minimize the required signal rate under the Asimov criterion, subject to the background-support requirements specified in appendix~\ref{app:responses_regions}.
The resulting elliptical region is kept fixed when evaluating the sensitivities under the Asimov and exact Poisson criteria.

Figure~\ref{fig:example_region} illustrates the elliptical selection for $(\MH,\MX)=(800,350)\GeV$, the mass hypothesis closest to the unweighted centroid of the scanned mass points. 
The 1D and 2D selections are applied separately to the same preselected sample.
\begin{figure}[tbp]
 \centering
 \includegraphics[width=\linewidth]{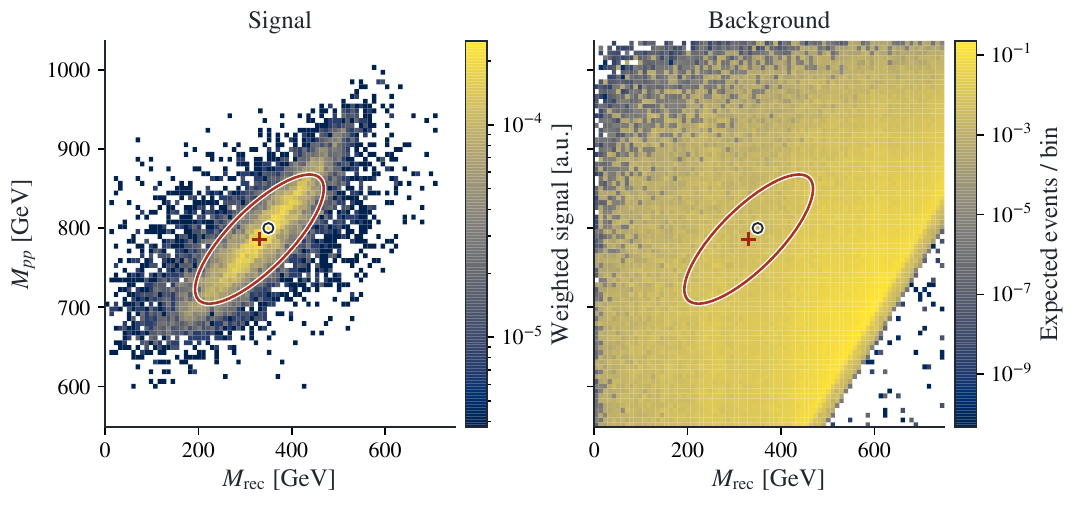}
 \caption{Distributions of the signal and background in the $(\Mpp,\Mrec)$ plane for $(\MH,\MX)=(800,350)\GeV$. Both distributions are shown using the same local $80\times80$ binning, with separate logarithmic colour scales. The contour and cross indicate the fixed elliptical signal region and its KDE centre, respectively. The open circle denotes the nominal mass hypothesis. Empty bins are left blank. The displayed mass range covers only part of the background sample.}
 \label{fig:example_region}
\end{figure}

\subsection{Statistical analysis}
\label{sec:stat}

Let $S$ and $B$ denote the expected signal and background yields after a given mass selection at an integrated luminosity of $\mathcal L=14.7\ifb$. We treat the nominal background yield as known. For the main sensitivity results, we use an exact Poisson counting criterion based on the conventional one-sided $2\sigma$ significance level~\cite{ParticleDataGroup:2024cfk}:
\begin{equation}
 n_c=\min\{n:\Pr(N\ge n\mid B)\le\Phi(-2)\},
 \qquad \Pr(N\ge n_c\mid S_{\min}+B)=0.5 .
 \label{eq:exact}
\end{equation}
Here $\Phi$ is the cumulative distribution function of the standard normal distribution, and $n_c$ is the minimum event count for which the background-only upper-tail probability does not exceed $\Phi(-2)$. Because of the discreteness of the Poisson distribution, the actual probability of rejecting the background-only hypothesis may be smaller than this threshold. The required signal yield $S_{\min}$ is defined such that the probability of observing at least $n_c$ events in the presence of signal and background is $50\%$. This sensitivity criterion is local to each mass hypothesis, with no correction for the look-elsewhere effect. It is distinct from the experimental 95\% $\CLs$ upper limits, which are discussed separately in appendix~\ref{app:atlas}.

We also use the Asimov significance~\cite{Cowan:2010js} to compare the counting selections with an idealized analysis of the recoil-mass spectrum under a common statistical criterion:
\begin{equation}
 Z_A=\sqrt{2\sum_j\left[(S_j+B_j)\ln\!\left(1+\frac{S_j}{B_j}\right)-S_j\right]} .
 \label{eq:asimov}
\end{equation}
Here $S_j$ and $B_j$ are the expected signal and background yields in bin $j$. 
We require $Z_A=2$ for both the single-region counting analysis and the 19-bin recoil-mass spectrum, treating the bin counts as independent Poisson variables with known background means $B_j>0$.
The spectrum analysis includes all 19 recoil-mass bins, including those not eligible for the single-window analysis.
All 19 bins satisfy the background-support requirements, with a minimum original-event-level $N_{\rm eff}$ of $65.8$. The counting and spectrum analyses use the same nominal background model and preselected signal template.

Both statistical approaches assume known background means and do not include nuisance-parameter fitting or uncertainties arising from finite simulation samples~\cite{Barlow:1993dm}. The effective number of entries defined in section~\ref{sec:regions} characterizes the statistical support of the background template rather than the expected physical background yield.

\subsection{Signal efficiencies and cross-section normalization}
\label{sec:rates}

We parameterize the signal rate by the on-shell exclusive production cross section multiplied by the branching fractions of the parent and invisible states,
\begin{equation}
 \sigma\times\Br \equiv \sigma\bigl(pp\to p'(\gamma\gamma\to H)p'\bigr)\,\Br(H\to ZX)\,\Br(X\to\mathrm{inv}).
 \label{eq:rz}
\end{equation}
For the fixed reference signal template, we express the sensitivity in terms of an on-shell-equivalent value of this rate. Let $\sigma_H^{\rm ref}$ denote the reference on-shell production cross section calculated using the EDFF photon luminosity and survival factor described in appendix~\ref{app:width}. The reference branching fractions introduced in section~\ref{sec:model} give $(\sigma\times\Br)_{\rm ref}=0.5\,\sigma_H^{\rm ref}$.

Let $W_{S,\mathrm{gen}}$, $W_{S,\mathrm{pre}}$ and $W_{S,i}$ denote the sums of signal weights at generation level, after common preselection, and after final selection $i=\mathrm{1D},\mathrm{2D}$, respectively. The cumulative signal efficiencies after common preselection and final selection are $\es{pre}=W_{S,\mathrm{pre}}/W_{S,\mathrm{gen}}$ and $\epsilon_{S,i}=W_{S,i}/W_{S,\mathrm{gen}}$. The conditional signal efficiency, $\epsilon^{\mathrm{cond}}_{S,i}=\epsilon_{S,i}/\es{pre}\equiv f_i$, measures the fraction of the weighted preselected signal retained by the final selection.

For each mass hypothesis, let $\sigma_{\rm gen}$ denote the generated cross section of the complete cascade, extracted from the LHE initialization block. Keeping the reference signal distributions and selection efficiencies fixed, we obtain the expected signal yield and the required rate for selection $i$ as
\begin{equation}
 S_i=\mathcal L\epsilon_i\sigma_{\rm gen}
        \frac{\sigma\times\Br}{(\sigma\times\Br)_{\rm ref}},
 \qquad
 (\sigma\times\Br)_{\min,i}
 = \frac{S_{\min,i}}{\mathcal L\epsilon_i}
   \frac{(\sigma\times\Br)_{\rm ref}}{\sigma_{\rm gen}} .
 \label{eq:rate}
\end{equation}
Here $\epsilon_i=\epsilon_{S,i}$. The generated cross section $\sigma_{\rm gen}$ already includes the branching fractions for $Z\to ee,\mu\mu$, while the reconstruction and track-veto weights are included in $\epsilon_i$. These factors must therefore not be applied again in eq.~\eqref{eq:rate}. The same normalization is used for the individual bins in the recoil-mass spectrum analysis.

We also define the effective signal cross section after common preselection as $\rpre=\mathbb E[N_S^{\mathrm{pre}}]/\mathcal L$, where $\mathbb E[N_S^{\mathrm{pre}}]$ is the expected signal yield after common preselection. The final signal yield is then $S_i=\mathcal L {\rpre}f_i$, and the corresponding threshold is $S_{\min,i}/(\mathcal L f_i)$. This threshold does not require the reference production-rate conversion in eq.~\eqref{eq:rate}. The results are presented in appendix~\ref{app:rates}.

For the background, we denote by $B_{\mathrm{nom}}$ the total nominal background yield over $0\le\Mrec<1000\GeV$, including the contributions outside the 19 recoil-mass windows. The background yield $B_i$ after selection $i$ is obtained by summing the corresponding background weights within the signal region. We define the conditional background efficiency as $\epsilon^{\mathrm{cond}}_{B,i}=B_i/B_{\mathrm{nom}}$. Unlike the conditional signal efficiency, which is defined relative to the weighted signal preselection, this quantity is defined relative to the final nominal background model after veto transfer.
\begin{table}[!htbp]
 \centering
 \footnotesize
 \setlength{\tabcolsep}{3pt}
 \caption{Signal cutflow and final-selection results for six representative mass hypotheses, each with $10^5$ generated events. All cumulative signal efficiencies are defined relative to the generated sum of weights. OS--SF denotes opposite-sign, same-flavour dileptons satisfying the requirements in section~\ref{sec:selection}. The upper block includes the recoil-mass requirement $25\le\Mrec<975\GeV$, with generator weights only before applying the reconstruction and veto weights. The lower block gives the common preselection, without this recoil-mass requirement, and the two alternative final selections. The 1D recoil-mass window is selected using the exact Poisson criterion. The background yields and conditional background efficiencies refer to the nominal background model at $14.7\ifb$. The last row gives the required on-shell-equivalent rate for the 2D selection under the exact Poisson criterion.}
 \label{tab:cutflow}
\begin{tabular}{@{}lrrrrrr@{}}
\toprule
$(M_H,M_X)$ [GeV] & $(500,150)$ & $(500,350)$ & $(700,250)$ & $(800,350)$ & $(1000,200)$ & $(1000,900)$ \\
\midrule
\multicolumn{7}{@{}l}{\emph{Cumulative cutflow including the recoil-window range [\%]}} \\
OS--SF dileptons & 58.1 & 52.2 & 61.4 & 61.9 & 63.6 & 50.1 \\
Two-proton acceptance + response & 13.6 & 12.5 & 32.3 & 35.3 & 27.1 & 17.4 \\
$0.035\leq\xi_\pm\leq0.08$ & 4.49 & 4.16 & 18.4 & 14.6 & 3.60 & 2.11 \\
$\Mrec^2>0$ & 3.75 & 4.05 & 15.2 & 13.0 & 1.19 & 2.11 \\
$25\leq\Mrec<975\GeV$ & 3.73 & 4.05 & 15.2 & 13.0 & 1.18 & 2.11 \\
After reconstruction and veto weights & 1.60 & 1.73 & 6.50 & 5.54 & 0.505 & 0.902 \\
\midrule
\multicolumn{7}{@{}l}{\emph{Common preselection and parallel final selections}} \\
Common preselection, $\es{pre}$ [\%] & 1.60 & 1.73 & 6.51 & 5.55 & 0.510 & 0.902 \\
1D recoil window [GeV] & $[175,225)$ & $[325,375)$ & $[225,275)$ & $[325,375)$ & $[75,125)$ & $[825,875)$ \\
\quad 1D: $\esc{1D}$ [\%] & 28.8 & 34.9 & 21.4 & 20.1 & 14.9 & 29.1 \\
\quad 1D: $\es{1D}$ [\%] & 0.462 & 0.605 & 1.39 & 1.11 & 0.0761 & 0.263 \\
\quad 1D: $B_1$ & 1.66 & 3.60 & 3.18 & 3.60 & 0.812 & 1.18 \\
\quad 1D: $\ebc{1D}$ [\%] & 1.93 & 4.18 & 3.70 & 4.18 & 0.945 & 1.37 \\
\quad 2D: $\esc{2D}$ [\%] & 73.3 & 63.5 & 71.0 & 65.4 & 77.3 & 74.1 \\
\quad 2D: $\es{2D}$ [\%] & 1.17 & 1.10 & 4.62 & 3.63 & 0.394 & 0.668 \\
\quad 2D: $B_2$ & 1.57 & 1.65 & 3.27 & 2.36 & 0.230 & 2.82 \\
\quad 2D: $\ebc{2D}$ [\%] & 1.82 & 1.92 & 3.80 & 2.75 & 0.267 & 3.28 \\
\midrule
2D: $(\sigma\times\Br)_{\min,2}$ [fb] & 282 & 389 & 102 & 126 & 392 & 543 \\
\bottomrule
\end{tabular}
\end{table}

The six mass hypotheses in table~\ref{tab:cutflow} include two points at the lowest resonance mass, the representative point shown in figure~\ref{fig:example_region}, the points with the lowest exact 2D thresholds in $\sigma\times\Br$ and $\rpre$, respectively, and a point close to the two-body decay threshold. 
The cumulative signal efficiencies and conditional background efficiencies for all 143 mass hypotheses are given in appendix~\ref{app:efficiencies}.
The common preselection efficiency varies from $0.277\%$ to $7.37\%$ across the full mass grid.

\section{Sensitivity to resonant \texorpdfstring{$Z+$invisible}{Z+invisible} production}
\label{sec:results}
\label{sec:nominal}

\subsection{Cross-section sensitivity}
\label{sec:absolute_rates}

Figure~\ref{fig:template_rates} shows the required on-shell-equivalent $\sigma\times\Br$ for the fixed reference signal template using the 2D elliptical selection. For the exact Poisson criterion, the required rate ranges from $102$ to $965\fb$ across the 143 mass hypotheses, with a median of $188\fb$. 
The required $\sigma\times\Br$ is lowest at $(\MH,\MX)=(700,250)\GeV$.
Figure~\ref{fig:slices} compares the 1D and 2D counting sensitivities along two representative mass slices. 

Table~\ref{tab:results_summary} summarizes the required rates and sensitivity gains under the two statistical criteria. For the same 2D elliptical regions, the Asimov criterion gives a median required rate of $166\fb$. At low background yields, the discrete critical event count in the exact Poisson criterion can lead to appreciable differences from the Asimov estimate. The exact 2D threshold is more than $20\%$ higher than the Asimov threshold at 39 mass hypotheses. The choice of the best eligible 1D recoil-mass window also changes at 23 hypotheses when switching between the two statistical criteria.
\begin{figure}[!htbp]
 \centering
 \includegraphics[width=\linewidth]{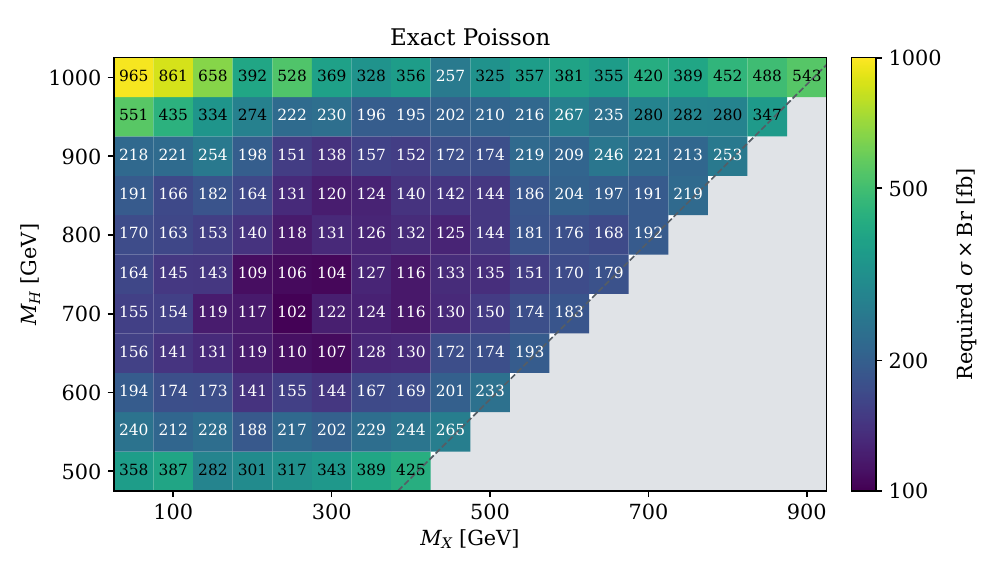}
 \caption{Required on-shell-equivalent $\sigma\times\Br$ for the fixed reference signal template at $13\TeV$ and $14.7\ifb$, obtained using the 2D elliptical selection and the exact local Poisson criterion with known background and $50\%$ power. Each coloured cell represents an evaluated mass hypothesis, with the required value given to three significant figures. No interpolation is applied. Grey cells denote mass hypotheses for which the on-shell two-body decay is kinematically forbidden, $\MH\leq\MX+m_Z$.}
 \label{fig:template_rates}
\end{figure}
\begin{figure}[tbp]
 \centering
 \includegraphics[width=\linewidth]{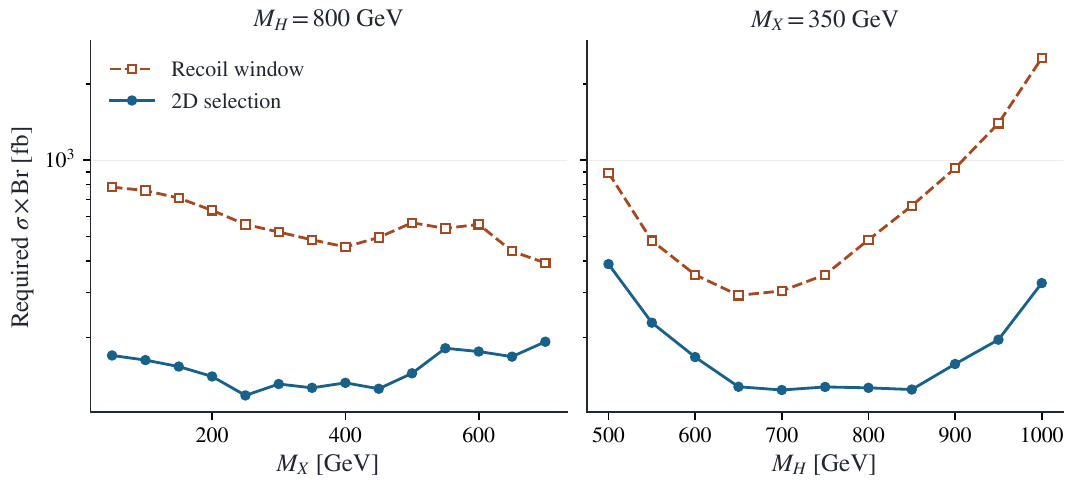}
 \caption{Comparison of the 1D recoil-mass window and the 2D elliptical selection using the exact Poisson criterion with known background. The left and right panels show the required on-shell-equivalent $\sigma\times\Br$ as functions of $\MX$ at $\MH=800\GeV$ and of $\MH$ at $\MX=350\GeV$, respectively. Both panels use the fixed reference signal template at $13\TeV$ and $14.7\ifb$. 
 }
 \label{fig:slices}
\end{figure}
\begin{figure}[tbp]
 \centering
 \includegraphics[width=\linewidth,height=.79\textheight,keepaspectratio]{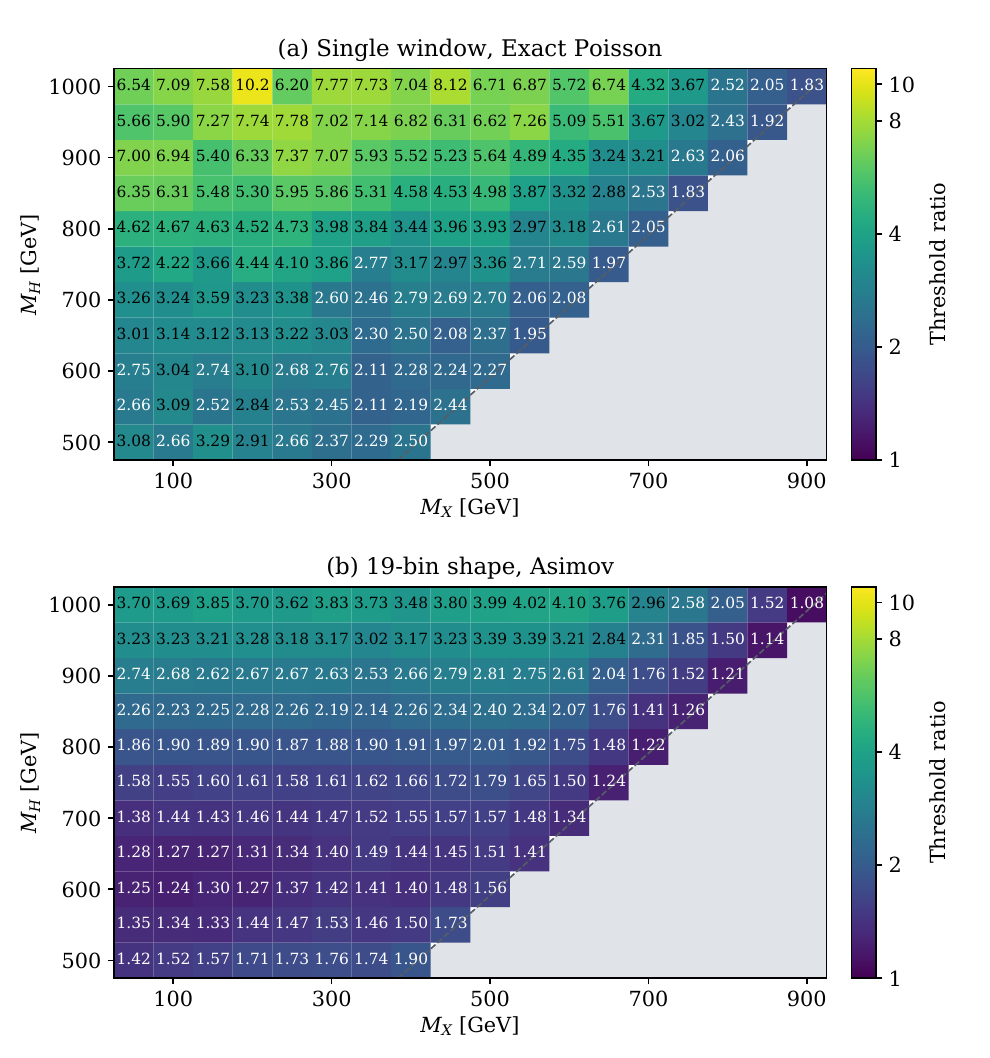}
 \caption{Sensitivity gain of the fixed 2D elliptical selection relative to the recoil-mass-only analyses at $13\TeV$ and $14.7\ifb$ with the nominal background model. The gain is defined as the required $\sigma\times\Br$ for the recoil-mass-only analysis divided by that for the 2D selection at the same mass hypothesis. Panel (a) compares the best eligible 1D recoil-mass window with the 2D selection using the exact Poisson criterion. Panel (b) compares the idealized 19-bin recoil-mass spectrum with the same 2D selection using the Asimov criterion for both analyses. Both panels use the same colour scale, with the ratios given to three significant figures.}
 \label{fig:gain}
\end{figure}

\subsection{Dependence on the resonance and invisible masses}
\label{sec:massdependence}

The dependence of the rate sensitivity on $\MH$ and $\MX$ arises from both the signal kinematics and the event selection. 
In the on-shell, collinear limit, the resonance mass determines the product of the true proton momentum losses through $\xi_+\xi_-\simeq\MH^2/s$, while their individual values depend on the parent rapidity.
The two-proton momentum-loss selection restricts the reconstructed rapidity range, especially near the boundaries of the allowed $\Mpp$ range.
The preselection efficiency therefore depends on both the resonance mass and the forward detector response. At fixed $\MH$, increasing $\MX$ reduces the momentum of the $Z$ boson in the parent rest frame, as given by eq.~\eqref{eq:Zrest}. This affects the lepton acceptance and the reconstructed signal distribution in the $(\Mpp,\Mrec)$ plane, especially near the two-body decay threshold.

For example, at $\MH=1000\GeV$, increasing $\MX$ from $200$ to $900\GeV$ increases the cumulative signal efficiency of the 2D selection from $0.394\%$ to $0.668\%$. The nominal background yield within the corresponding elliptical regions also increases, from $0.230$ to $2.82$ events (table~\ref{tab:cutflow}). Despite the higher signal efficiency, the required on-shell-equivalent $\sigma\times\Br$ increases from $392$ to $543\fb$ under the exact Poisson criterion. The absolute rate sensitivity thus depends not only on the signal efficiency, but also on the required signal yield and the reference production-rate conversion in eq.~\eqref{eq:rate}.

This distinction is also illustrated by the mass hypotheses at which the two rate measures reach their minimum values. The lowest exact 2D threshold in the effective signal cross section after common preselection, $\rpre$, occurs at $(\MH,\MX)=(1000,200)\GeV$, whereas the lowest on-shell-equivalent $\sigma\times\Br$ is obtained at $(700,250)\GeV$, where the common preselection efficiency is $6.51\%$. The most sensitive mass hypothesis after preselection therefore need not coincide with that for the on-shell-equivalent production rate.

\subsection{Sensitivity improvement relative to a recoil window}
\label{sec:gain}

To understand the sensitivity improvement from the 2D elliptical selection, we compare it with the best eligible 1D recoil-mass window under the same exact Poisson criterion. 
For a given mass hypothesis, both selections share the same integrated luminosity and reference production-rate conversion. Using $\epsilon_i=\es{pre}f_i$ in eq.~\eqref{eq:rate}, these factors and the common preselection efficiency cancel in the ratio of the required rates, giving
\begin{equation}
 G=\frac{(\sigma\times\Br)_{\min,1}}{(\sigma\times\Br)_{\min,2}}
  =\frac{f_2}{f_1}\,\frac{S_{\min,1}}{S_{\min,2}} .
 \label{eq:gain_decomposition}
\end{equation}
Here $i=1$ and $i=2$ denote the 1D and 2D selections, respectively. The first factor quantifies the improvement in signal retention after common preselection, while the second accounts for the change in the required signal yield due to the different background yields. The latter depends on both the expected background yield and the discrete critical event count in the exact Poisson criterion. The sensitivity gain ranges from $1.83$ to $10.2$, with a pointwise median of $3.32$, and exceeds unity at all 143 mass hypotheses (figure~\ref{fig:gain}(a) and table~\ref{tab:results_summary}).

Across the mass grid, the median conditional signal efficiency increases from $22.6\%$ for the 1D recoil-mass window to $69.7\%$ for the 2D ellipse. The corresponding median conditional background efficiencies are $3.70\%$ and $2.75\%$, with ranges of $0.945$--$15.4\%$ and $0.115$--$12.7\%$, respectively. The 2D selection retains more preselected signal at all 143 mass hypotheses and reduces the nominal background yield at 104 of them. For example, at $(\MH,\MX)=(800,350)\GeV$, the best eligible 1D recoil-mass window is $[325,375)\GeV$. The 1D window and the 2D ellipse retain $20.1\%$ and $65.4\%$ of the preselected signal, respectively, with nominal background yields of $3.60$ and $2.36$ events (figure~\ref{fig:example_region} and table~\ref{tab:cutflow}).

Figure~\ref{fig:gain_components} shows the two components of the sensitivity gain defined in eq.~\eqref{eq:gain_decomposition}. At $(\MH,\MX)=(700,250)\GeV$, the signal-retention ratio $f_2/f_1$ is $3.31$, while the required-yield ratio $S_{\min,1}/S_{\min,2}$ is $1.02$. The improvement therefore arises predominantly from greater signal retention. At $(1000,200)\GeV$, both factors contribute substantially, with ratios of $5.18$ and $1.97$, respectively. At $(1000,900)\GeV$, the 2D selection has a higher required signal yield, giving $S_{\min,1}/S_{\min,2}=0.721$, but the signal-retention ratio of $2.54$ more than compensates for this effect.

The elliptical selection can accommodate a broader recoil-mass range while restricting events according to their reconstructed resonance mass. 
By following the correlation between the two mass observables, it improves signal retention throughout the mass grid, while the background yield may increase or decrease.
The sensitivity gain over a single recoil-mass window thus reflects the combined effect of the broader recoil-mass coverage and the additional resonance-mass constraint, rather than the contribution of the resonance-mass information alone. 
\begin{table}[!htbp]
 \centering
 \small
 \caption{Required signal rates and sensitivity gains across the 143 mass hypotheses at $13\TeV$ and $14.7\ifb$, for the fixed reference signal template and nominal background model with fixed yields. The sensitivity gain is calculated at each mass hypothesis as the ratio of the required rate for the recoil-mass-only analysis to that for the fixed 2D selection, using the same statistical criterion. The minimum, median and maximum gains are obtained from these pointwise ratios.}
 \label{tab:results_summary}
 \begin{tabular}{@{}cccc@{}}
 \toprule
 Comparison & Minimum & Median & Maximum \\
 \midrule
 \multicolumn{4}{@{}l}{\emph{Required on-shell-equivalent $\sigma\times\Br$} [$\mathrm{fb}$]} \\
Exact Poisson, recoil window & $293$ & $645$ & $6310$ \\
Exact Poisson, fixed 2D region & $102$ & $188$ & $965$ \\
Asimov, recoil window & $255$ & $561$ & $5270$ \\
Asimov, fixed 2D region & $98$ & $166$ & $727$ \\
Asimov, 19-bin recoil shape & $141$ & $290$ & $2690$ \\
\midrule
\multicolumn{4}{@{}l}{\emph{Pointwise gain $G$ [dimensionless]}} \\
Exact Poisson, recoil window / 2D & $1.83$ & $3.32$ & $10.2$ \\
Asimov, recoil window / 2D & $1.77$ & $3.28$ & $8.82$ \\
Asimov, recoil shape / 2D & $1.08$ & $1.76$ & $4.10$ \\
 \bottomrule
 \end{tabular}
\end{table}
\begin{figure}[!htbp]
 \centering
 \includegraphics[width=.84\linewidth]{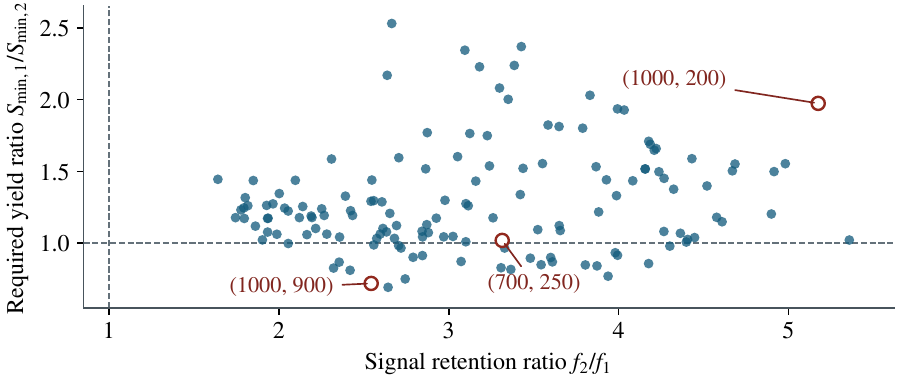}
 \caption{Decomposition of the sensitivity gain over the best eligible 1D recoil-mass window, as defined in eq.~\eqref{eq:gain_decomposition}, using the exact Poisson criterion at $13\TeV$ and $14.7\ifb$. Each point represents one of the 143 mass hypotheses. Points to the right of the vertical unity line correspond to greater signal retention in the 2D ellipse, while points above the horizontal unity line correspond to a lower required signal yield. The labelled mass hypotheses $(\MH,\MX)$ are given in GeV.}
 \label{fig:gain_components}
\end{figure}

\subsection{Comparison with the recoil-mass spectrum}
\label{sec:shape}

A single $50\GeV$ recoil-mass window uses only part of the available information in the recoil-mass distribution. A binned spectrum analysis can exploit signal contributions outside the selected window and the different signal-to-background ratios across the bins. To provide a stronger recoil-mass-only benchmark, we compare the fixed 2D elliptical selection with the idealized 19-bin recoil-mass likelihood described in section~\ref{sec:stat}, using the Asimov criterion for both analyses.

The pointwise sensitivity gain is defined as $G_{\rm shape}=(\sigma\times\Br)_{\min,\mathrm{shape}}^{\rm A}/(\sigma\times\Br)_{\min,2}^{\rm A}$. It ranges from $1.08$ to $4.10$, with a median of $1.76$, compared with $3.28$ for the single-window comparison under the same Asimov criterion (table~\ref{tab:results_summary} and figure~\ref{fig:gain}(b)). 
The smaller gain reflects the improved sensitivity of the recoil-mass-only analysis when information from all 19 bins is included.
Nevertheless, the 2D elliptical selection yields a lower required signal rate at all 143 mass hypotheses under the nominal background model.
The remaining gain characterizes the performance of a 2D elliptical counting analysis relative to a 1D binned likelihood, rather than the isolated contribution of the resonance-mass information.

\subsection{Robustness, experimental reference and physical interpretation}
\label{sec:robustness_main}

We examine the robustness of the sensitivity gain over the recoil-mass window under variations of the background model. 
Keeping the 2D elliptical regions fixed, we repeat the comparison for eleven background scenarios, reselecting the 1D window in each scenario.
Across the 1,573 evaluations, the exact sensitivity gain ranges from $1.59$ to $10.4$, with a median of $2.91$ for the worst-scenario gains at individual mass hypotheses. We further consider twelve training/test splits of the background sample by original central event. The exact sensitivity gain ranges from $1.82$ to $10.4$ across the 1,716 test evaluations. The 2D selection improves the sensitivity in every evaluation (figure~\ref{fig:robustness} and appendix~\ref{app:background_variations}). These tests indicate that the improvement persists under the considered variations of background correlations, veto transfer, normalization and event grouping. They probe the robustness of the results within the background model, rather than providing an estimate of experimental systematic uncertainties. In an experimental analysis, proton timing measurements can further help associate the forward protons with the central interaction~\cite{Cerny:2020rvp,ATLAS:2024ztz}.

The published ATLAS observed and expected 95\% $\CLs$ upper limits provide a separate experimental reference. 
Their interpretation using the historical cascade-template normalization is discussed in appendix~\ref{app:atlas}.
These limits use a different statistical criterion from the local sensitivity estimates presented here and are not used to calculate the sensitivity gains.

The improvement in kinematic sensitivity does not necessarily imply that the required signal rate can be achieved within a given resonance-width range. For the reference on-shell photon-fusion production mechanism, the signal rate satisfies the necessary bound $\sigma\times\Br\le C_{\gamma\gamma}\Gamma_{\rm tot}/4$, where $C_{\gamma\gamma}$ is the production cross section per unit diphoton partial width. 
None of the 143 mass hypotheses satisfies the necessary rate condition for $\Gamma_{\rm tot}/\MH\leq0.05$ under either statistical criterion for the nominal background model.
For a relative-width requirement of $\Gamma_{\rm tot}/\MH\leq0.10$, 20 mass hypotheses satisfy the condition under the nominal exact Poisson criterion, of which seven satisfy it in all eleven background scenarios. 
Satisfying this rate condition is necessary but not sufficient for physical reach, which also depends on the resonance line shape and signal acceptance.
The derivation of the bound and its implications are discussed in appendix~\ref{app:width}.

\section{Conclusions}
\label{sec:conclusions}

We have investigated the sensitivity to resonant $Z+\mathrm{invisible}$ production through exclusive photon fusion at the LHC, $pp\to p'(\gamma\gamma\to H\to ZX)p'$, with $Z\to\ell^+\ell^-$ ($\ell=e,\mu$) and $X\to\mathrm{inv}$. By exploiting the correlation between the reconstructed resonance and recoil masses, we construct a 2D elliptical signal region for each mass hypothesis. At $\sqrt{s}=13\TeV$ and $14.7\ifb$, the required on-shell-equivalent $\sigma\times\Br$ for the fixed reference signal template ranges from $102$ to $965\fb$, with a median of $188\fb$ across the 143 mass hypotheses, 
using the exact Poisson criterion with known background, a local one-sided $2\sigma$ threshold and $50\%$ power.

The 2D selection achieves a median pointwise sensitivity gain of $3.32$ over the best eligible recoil-mass window under the same exact Poisson criterion. 
The median gain over an idealized 19-bin recoil-mass spectrum is $1.76$, using the Asimov criterion for both analyses.
The elliptical selection retains more preselected signal at all 143 mass hypotheses, increasing the median conditional signal efficiency from $22.6\%$ to $69.7\%$, while reducing the nominal background yield at 104 of them.
The sensitivity advantage over the single-window analysis persists under all the considered background model variations and central-event test splits.

The absolute rate sensitivities are conditional on the reference signal template, the detector-response model and the approximate background model calibrated to ATLAS marginal distributions. Under the reference on-shell production mechanism, none of the mass hypotheses satisfies the necessary rate condition for a relative resonance width of at most $5\%$. The improvement in kinematic sensitivity is therefore distinct from the question of whether a particular resonance can provide the required signal rate. Our results demonstrate the potential of combining the resonance and recoil masses in proton-tagged searches for resonant $Z+\mathrm{invisible}$ production. A dedicated experimental analysis with a validated detector response and a data-constrained joint background distribution would be needed to establish the physical reach of this approach.

\appendix

\section{Detector response and background estimation}
\label{app:response}

The forward detector response introduced in section~\ref{sec:selection} is based on the digitized AFP acceptance and 2017 response curves~\cite{ATL-FWD-PUB-2024-001,ATLAS:2026roi}. The geometric acceptance depends on the proton arm, station setting and true momentum loss $\xi$, as given in AFP figure~25. The combined relative uncertainties reported in AFP figure~26 range approximately from $11.2\%$ to $13.8\%$ in the relevant $\xi$ bins and are used as independent Gaussian smearing widths for the two proton arms. This prescription approximates the forward detector response without separating the contributions from the momentum scale, resolution and correlations between the two arms. A more detailed response model would also need to account for beam optics, detector alignment, event migrations, incorrect proton association and possible overlap between geometric acceptance and reconstruction efficiency~\cite{ATL-FWD-PUB-2024-001,CMS:2022hly}.

For the signal samples, the dilepton selection follows section~\ref{sec:selection}. If multiple pairs satisfy the selection, the pair with the smallest $|m_{\ell\ell}-m_Z|$ is selected, with the largest $p_T^{\ell\ell}$ used to break ties.
For the background samples, the opposite-sign, same-flavour and individual-lepton kinematic requirements are applied before calibration to ATLAS figure~12. Among the qualifying pairs, the pair with the largest scalar sum $p_{T,\ell_1}+p_{T,\ell_2}$ is selected, with the smallest $|m_{\ell\ell}-m_Z|$ used to break ties. The additional requirements on the dilepton mass, dilepton transverse momentum and proton momentum losses are imposed after calibration. The effects of vertex selection, trigger, lepton identification, isolation and impact-parameter requirements are not fully modelled.

Following the background-mixing procedure described in section~\ref{sec:background}, we make 100 pairing attempts per selected central event using independent proton draws from the reference pool. Only pairings satisfying the selection requirements are retained. The reuse of central events, the common proton pool and the calibration of the full sample introduce correlations among the weighted background entries. The final event weight is given by
\begin{equation*}
 \begin{aligned}
 w_{\mathrm{final}}&=w_{\mathrm{xsec}}\,w_{\mathrm{central}}\,\frac{1}{100}\,
                   w_{\xi,\mathrm{corr}}\,T_{\mathrm{veto}}\,K_{\mathrm{norm}},\\
 K_{\mathrm{norm}}&=86/B_{\mathrm{raw}} .
 \end{aligned}
\end{equation*}
Here $w_{\mathrm{xsec}}$ accounts for the process cross section, integrated luminosity and number of reconstructed events before central selection. The factors $w_{\mathrm{central}}$ and $w_{\xi,\mathrm{corr}}$ calibrate the central and forward/recoil distributions to ATLAS figure~12, respectively. The mass-dependent track-veto factor $T_{\mathrm{veto}}$ is obtained from the ratio of expected yields with and without the veto in ATLAS tables~4 and~5~\cite{ATLAS:2026roi,hepdata.169548.v1}. The factor $1/100$ accounts for the number of forward-pairing attempts per central event. The sum of weights before the final normalization is $B_{\mathrm{raw}}\simeq345$ over $0\le\Mrec<1000\GeV$, giving $K_{\mathrm{norm}}\simeq0.249$. Only the overall normalization, rather than the shape of the recoil-mass distribution, is adjusted to ATLAS figure~13(d). Of the $8.00\times10^5$ reconstructed background events, $2.02\times10^5$ pass the central selection. The final background sample contains $4.70\times10^6$ accepted pairings from $1.45\times10^5$ distinct original central events, with $7.22\times10^3$ occupied cells used in the forward/recoil calibration.

The experimental inputs are taken from the supplied 
HEPData export associated with the ATLAS publication~\cite{ATLAS:2026roi,hepdata.169548.v1}. 
For ATLAS figure~13(d), comparison with the published distributions and data-to-prediction ratios indicates that the series labelled \emph{Data} and \emph{Background} in the supplied HEPData export correspond to the expected background and observed event counts, respectively. We assign the two series accordingly.
Three empty observed entries and one empty background entry are displayed as zero for plotting purposes, without interpreting them as measured zeros. The observed yields are shown with illustrative $\sqrt{N_{\rm obs}}$ error bars rather than the full experimental uncertainties. The observed and expected yields of 86 and 96.6, respectively, refer to the 20 bins over $0\le\Mrec<1000\GeV$, while 88.15 is the sum of the 19 expected central values in ATLAS table~5.

The two-proton reconstruction weight for the signal is $0.92^2=0.8464$. As described in section~\ref{sec:rates}, the additional recoil-mass requirement $25\le\Mrec<975\GeV$ in the upper block of table~\ref{tab:cutflow} is not imposed in the common preselection used for the final 1D and 2D analyses. The signal efficiencies are normalized to the generated LHE sum of weights and therefore refer to the specified cascade template rather than an independently established inclusive signal acceptance. The conditional background efficiencies are normalized to the full nominal background yield over $0\le\Mrec<1000\GeV$, including the contributions outside the 19 recoil-mass windows.

\subsection{Representative elliptical region and reconstruction scope}
\label{app:responses_regions}

We describe the numerical procedure for constructing the elliptical signal regions introduced in section~\ref{sec:regions}. For the KDE, each mass variable is standardized using its weighted median and $1.4826$ times its weighted median absolute deviation (MAD). If the numerical MAD is at or below $10^{-9}$, the scale is instead taken from the square root of the corresponding diagonal element of the regularized weighted covariance. Scales at or below $10^{-9}$ are set to unity. For samples with more than 6000 entries, 6000 entries are resampled with replacement in proportion to their signal weights and assigned equal weights for the KDE. Otherwise, the full weighted sample is used. The Gaussian KDE uses Scott's bandwidth.

The search range for the KDE mode is defined by the unweighted 0.5th and 99.5th percentiles of each standardized coordinate, with the bounds clipped to $[-6,6]$.
The maximum-density point on a $65\times65$ grid is used as the starting point of the L-BFGS-B optimization. If the optimization fails, the grid maximum is retained; if the KDE search fails, the weighted geometric median is used instead. 
The default base random seed in the available KDE implementation is $s_0=20260913$, with a mass-dependent resampling seed
\begin{equation*}
 s_{\rm point}=s_0+1009\,\operatorname{round}(\MH/\mathrm{GeV})
                 +9176\,\operatorname{round}(\MX/\mathrm{GeV}).
\end{equation*}
The sensitivity calculations use the fixed elliptical regions without repeating the KDE resampling or fit.

At the fixed centre $\boldsymbol\mu$, the scatter matrix $C$ is initialized using the signal-weighted second moment about that centre. 
In each Huber iteration, the original signal weight is multiplied by $\min(1,c/d)$ (unity for $d=0$), where $c$ is the downweighting threshold and $d$ is the Mahalanobis distance computed from the current scatter matrix.
The weighted second moment is then recalculated about the same centre. 
For the scatter matrix $C$ expressed numerically in $\mathrm{GeV}^2$, the eigenvalues are floored at $\max(10^{-8}\lambda_{\max},10^{-8})$ during initialization and at each iteration.
The procedure stops after convergence, $\|C_{\rm new}-C\|_F\le10^{-6}(1+\|C\|_F)$, or after a maximum of 60 iterations.

The ellipse radius is selected from 121 linearly spaced values between $R_{\min}=0.4$ and $R_{\max}=\min(8,\max(4,1.05q_{0.995}))$, where $q_{0.995}$ is the signal-weighted 99.5th percentile of the Mahalanobis distance. The optimization minimizes the required signal strength for $Z_A=2$ at $\mathcal L=14.7\ifb$. Eligible regions must have a positive background yield, a finite positive objective, at least 12 effective entries at the mixed-pairing level and at least 12 distinct original central events. The fixed elliptical regions have KDE centres, a Huber parameter of $c=2.5$, 7--13 Huber iterations and radii ranging approximately from $0.970$ to $1.77$.
Of the 2,717 mass-hypothesis--window combinations, we retain the 1,640 originally classified as eligible. 

As a representative example, for $(\MH,\MX)=(800,350)\GeV$, the KDE centre is approximately $(786,331)\GeV$ in $(\Mpp,\Mrec)$ order. The independent elements of the scatter matrix are $(C_{11},C_{12},C_{22})=(3.49,4.61,9.99)\times10^3\,\mathrm{GeV}^2$, and the ellipse radius is $R=1.38$. The corresponding nominal background yield and cumulative signal efficiency are $2.36$ events and $\epsilon_2=3.63\%$, respectively. Both statistical analyses use the full-precision ellipse parameters and the strict selection condition in eq.~\eqref{eq:ellipse}.

Checks against the available analysis-level event records support the signal and background yields obtained with the fixed elliptical regions and recoil-mass windows. These checks do not constitute an independent verification of the complete original simulation chain, including the exact UFO implementation, generator executable and event linkage through preselection.

\subsection{Background variations and event-level splits}
\label{app:background_variations}
\label{sec:robustness}

To examine the robustness of the sensitivity gains discussed in section~\ref{sec:robustness_main}, we consider eleven background scenarios: the nominal background weights $w$, a rescaling to the expected total yield using $(96.6/86)w$, four correlation variations, four track-veto variations and an additional exclusive contribution.

The four correlation variations are constructed by multiplying the nominal weights by $\exp(\pm0.5z_+z_-)$ or $\exp[\pm0.5z_T(z_++z_-)/2]$, labelled \emph{Arm corr.} and \emph{Central--forward}, respectively, in figure~\ref{fig:robustness}, with each sign defining a separate scenario.
Here $z_\pm=(i_\pm-11)/11$ and $z_T=(i_T-5)/5$. The bin index for each variable is obtained by taking the integer part of $(x-x_0)/\Delta x$, truncated toward zero and clipped to the corresponding inclusive range specified below:
\begin{center}
 \small
 \begin{tabular}{@{}cccc@{}}
  \toprule
  Axis in sweep order & $x_0$ & $\Delta x$ & Index range\\
  \midrule
  $\xi_+$ & $0.035$ & $0.002$ & $0$--$22$\\
  $\xi_-$ & $0.035$ & $0.002$ & $0$--$22$\\
  $\Mrec$ & $0\GeV$ & $50\GeV$ & $0$--$19$\\
  $p_T^{\ell\ell}$ & $0\GeV$ & $10\GeV$ & $0$--$10$\\
  $m_{\ell\ell}$ & $0\GeV$ & $10\GeV$ & $0$--$20$\\
  \bottomrule
 \end{tabular}
\end{center}
For each correlation variation, iterative proportional fitting~\cite{Deming:1940raking,Darroch:1972gis} is applied to the occupied cells to restore the nominal weighted marginal distributions along the five axes, in the order listed above. The convergence criterion requires the largest absolute marginal bin-yield residual, normalized to 86, to be below $10^{-10}$, with a maximum of 500 sweeps. The largest residual after convergence is $9.74\times10^{-11}$. These variations therefore modify the correlations between the variables while preserving the specified marginal distributions to the stated numerical precision.

The four track-veto scenarios are obtained by multiplying the nominal weights by $1\pm\delta$, where $\delta$ is the propagated relative uncertainty on the track-veto transfer factor. 
For each sign, we consider both the resulting weights (\emph{Veto}) and their rescaled values with the total yield restored to 86 (\emph{Veto shape}).
The uncertainty is assigned according to the 19 recoil-mass windows, using the corresponding end-bin values outside their range. The additional exclusive contribution is modelled by distributing one expected event among the simulated $\gamma\gamma\to\ell\ell,WW$ subset in proportion to its nominal weights.

For all eleven background scenarios, the 2D elliptical regions and signal efficiencies are kept fixed, while the 1D recoil-mass window is reselected using the same eligibility rules for each scenario and statistical criterion. Across the 1,573 evaluations, the Asimov sensitivity gain ranges from $1.71$ to $10.1$, with a median of $3.14$ for the worst-scenario gains at individual mass hypotheses.

To examine the effect of correlations among pairings sharing the same central event, we further consider twelve different training/test partitions of the same background sample, labelled Split~1--12 in figure~\ref{fig:robustness}.
All pairings originating from the same central event are assigned to the same partition within each split. The 1D recoil-mass window is selected using the training partition and evaluated using the test partition, while the 2D elliptical region remains fixed. The Asimov sensitivity gain ranges from $1.75$ to $9.26$ across the 1,716 test evaluations. 
Since the proton pool is shared between the partitions and both the background calibration and ellipse optimization are based on the full sample, these tests examine the dependence on event grouping within the background sample rather than providing fully independent validation samples.
Figure~\ref{fig:robustness} summarizes the results for both the Asimov and exact Poisson criteria.
\begin{figure}[tbp]
 \centering
 \includegraphics[width=\linewidth]{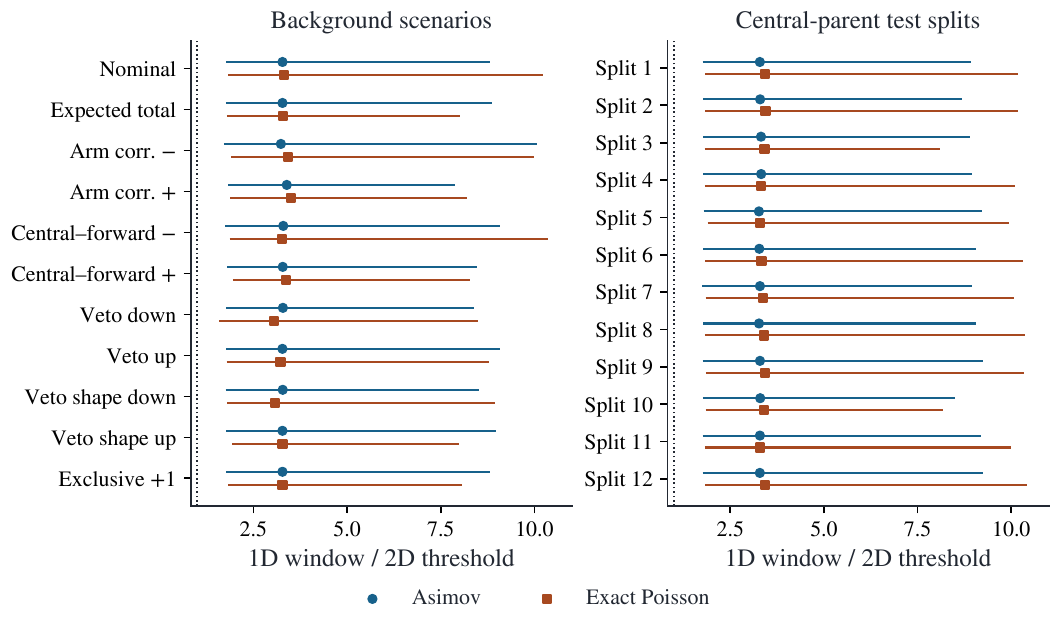}
 \caption{
 Sensitivity gains of the fixed 2D elliptical selection over the 1D recoil-mass window for eleven background scenarios (left) and twelve test splits by original central event (right), using the exact Poisson and Asimov criteria.
 Each interval indicates the range of pointwise gains across the evaluated mass hypotheses, and the corresponding marker denotes the median. For the background scenarios, the 1D window is reselected for each variation. For the event-level splits, the window is selected in the training partition and kept fixed when evaluated in the test partition.}
 \label{fig:robustness}
\end{figure}

\section{Supplementary sensitivity results and ATLAS limits}
\label{app:rates}
\label{app:atlas}

In addition to the exact Poisson counting sensitivities presented in section~\ref{sec:results}, figure~\ref{fig:asimov_rates} shows the required on-shell-equivalent $\sigma\times\Br$ for the same fixed 2D elliptical regions using the Asimov criterion. The corresponding rate thresholds for the 1D recoil-mass window, the 2D elliptical selection and the 19-bin recoil-mass spectrum are summarized in table~\ref{tab:results_summary}.

We also present the sensitivity in terms of the effective signal cross section after common preselection, $\rpre$, defined in section~\ref{sec:rates}. For the exact Poisson criterion and the fixed 2D elliptical selection, the required $\rpre$ ranges from $0.128$ to $0.776\fb$, with a median of $0.412\fb$ (figure~\ref{fig:rpre}). Unlike the on-shell-equivalent $\sigma\times\Br$, this rate is defined after common preselection and does not require the reference production-rate conversion.
\begin{figure}[tbp]
 \centering
 \includegraphics[width=\linewidth]{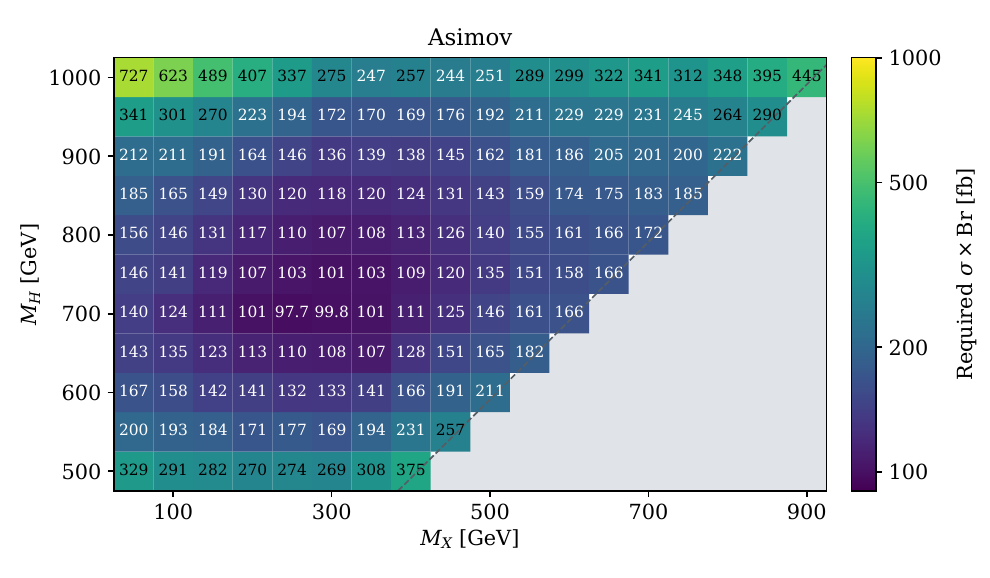}
 \caption{Required on-shell-equivalent $\sigma\times\Br$ for the fixed reference signal template at $13\TeV$ and $14.7\ifb$, using the same 2D elliptical regions as figure~\ref{fig:template_rates} and the Asimov criterion $Z_A=2$ with nominal known background. The cell labels give the required rates in fb to three significant figures. The mass-grid and boundary conventions follow figure~\ref{fig:template_rates}.}
 \label{fig:asimov_rates}
\end{figure}
\begin{figure}[tbp]
 \centering
 \includegraphics[width=\linewidth]{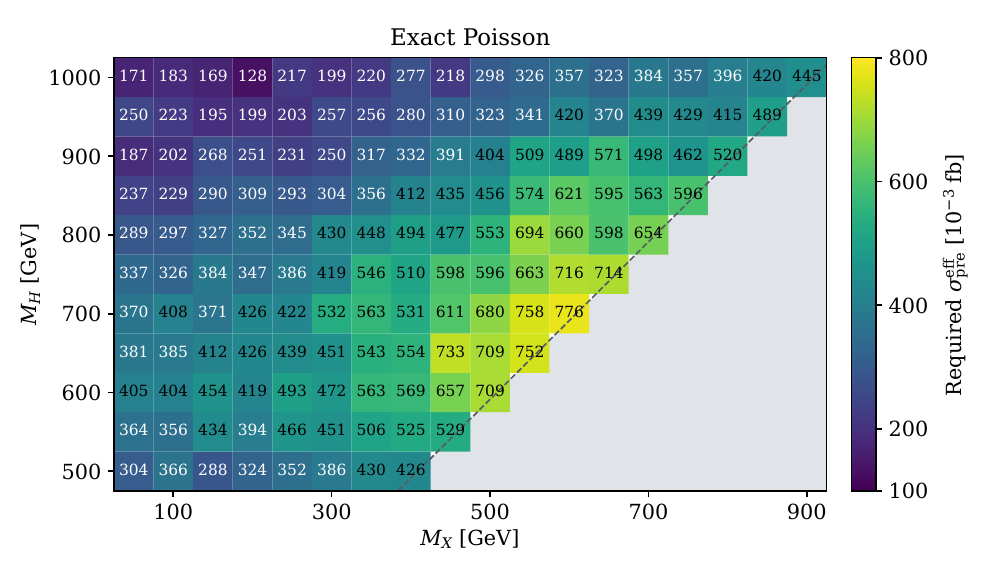}
 \caption{Required effective signal cross section after common preselection, $\rpre$, for the fixed 2D elliptical selection at $13\TeV$ and $14.7\ifb$, using the exact local Poisson criterion with known background. Both the cell labels and the colour scale are given in units of $10^{-3}\,\mathrm{fb}$. The mass-grid and boundary conventions follow figure~\ref{fig:template_rates}.}
 \label{fig:rpre}
\end{figure}
As a separate experimental reference, we consider the observed and expected 95\% $\CLs$ upper limits on the number of signal events, $S_{95}$, reported in ATLAS tables~4 and~5~\cite{ATLAS:2026roi,hepdata.169548.v1,Read:2002hq}.
For the template interpretation, we use the expected and observed event limits $S_{95}$ from ATLAS table~5 and convert them to template-dependent rate limits using the historical cascade-template normalization $R_{\rm template}=S_{95}/(\mathcal L\,b_{\rm ref}\,\epsilon_i)$, where $b_{\rm ref}=0.067263363$ is the reference leptonic $Z$ branching factor in this convention and $\epsilon_i$ is the cumulative signal efficiency of the corresponding recoil-mass window. 
At each mass hypothesis, we select the applicable window with the lowest converted expected limit and evaluate the observed limit in the same window.
The resulting observed and expected template-rate limits range from $228$ to $7.96\times10^3\fb$ and from $340$ to $7.54\times10^3\fb$, respectively.

Unlike the historical template-rate normalization, eq.~\eqref{eq:rate} uses the generated cascade cross section $\sigma_{\rm gen}$ and the reference on-shell rate without an additional factor of $b_{\rm ref}$.
The converted template-rate limits are therefore distinct from both the official ATLAS visible cross-section limits and the local sensitivity thresholds presented in section~\ref{sec:results}. They provide a separate experimental comparison and are not used to determine the sensitivity gains of the 2D elliptical selection.

\section{Reference production cross sections and resonance-width constraints}
\label{app:width}

The reference on-shell production cross sections $\sigma_H^{\rm ref}$ in eq.~\eqref{eq:rate} are calculated using the EDFF photon luminosity for the eleven resonance masses at $13\TeV$. 
We adopt the 8 July 2022 gamma-UPC source definition~\cite{Shao:2022cly}. 
The reference parameters are $R_p=0.877\,\,\mathrm{fm}$ for the proton radius and $\alpha=1/137$ for the fine-structure constant.
With $u=\ln(s/\mathrm{GeV}^2)$, the probability of no additional inelastic interaction is described by the survival factor
\begin{equation}
 P_{\rm surv}(b)=\big[1-\exp(-b^2/(2B_{\rm el}))\big]^2,\qquad
 B_{\rm el}=(9.7511+0.222796u+0.0179103u^2)\,\mathrm{GeV}^{-2}.
 \label{eq:edff}
\end{equation}
Here $b$ is the transverse separation of the protons in inverse-energy units. The reference cross section for on-shell scalar production is given by
\begin{equation*}
 \sigma_H^{\rm ref}=\frac{4\pi^2}{\MH^2}
 \left.\frac{d\mathcal L_{\gamma\gamma}^{\rm EDFF}}{dW}\right|_{W=\MH}
 \Gamma_{\gamma\gamma}^{\rm ref}.
\end{equation*}
The photon luminosity $d\mathcal L_{\gamma\gamma}^{\rm EDFF}/dW$, where $W$ is the diphoton invariant mass, includes the survival factor $P_{\rm surv}$ and is expressed in $\mathrm{GeV}^{-1}$.
The quantities $W$, $\MH$ and $\Gamma_{\gamma\gamma}^{\rm ref}$ are expressed in GeV. Using $1\,\mathrm{GeV}^{-2}=3.894\times10^{11}\fb$, the reference production cross sections for the eleven resonance masses range from $0.164$ to $0.691\fb$. 
Independent numerical integrations agree within $0.0287\%$ before matching the numerical conventions and within $6.9\times10^{-11}$ in relative terms after adopting common constants and integration bounds.
This comparison checks the numerical integration of the specified photon luminosity, rather than its theoretical uncertainty.

For the interactions in eq.~\eqref{eq:lagrangian}, the tree-level partial widths of $H_1\to\gamma\gamma$, $H_1\to ZA_x$ and $A_x\to X_D\bar X_D$ are given by
\begin{align}
 \Gamma_{\gamma\gamma}&=g_{H\gamma\gamma}^2\MH^3/(64\pi),\\
 \Gamma_{ZA_x}&=\frac{g_Z^2\lambda^{3/2}(\MH^2,m_Z^2,\MX^2)}
                     {16\pi\MH^3m_Z^2},\\
 \Gamma_{X_D\bar X_D}&=\frac{y^2\MX}{8\pi}\sqrt{1-4m_{X_D}^2/\MX^2},
\end{align}
where $\lambda$ is the kinematic function defined in section~\ref{sec:kinematics}, and the expressions apply above the corresponding decay thresholds. For a given resonance mass and the same on-shell production mechanism, we define $C_{\gamma\gamma}=\sigma_H^{\rm ref}/\Gamma_{\gamma\gamma}^{\rm ref}$, such that the production cross section is proportional to the diphoton partial width. %
The condition $\Gamma_{\gamma\gamma}+\Gamma_{ZA_x}\le\Gamma_{\rm tot}$ with nonnegative partial widths implies, by the arithmetic--geometric mean inequality, that the product of the corresponding parent branching fractions cannot exceed $1/4$.
Together with $\Br(X\to\mathrm{inv})\le1$, this gives an upper bound on the signal rate and hence a necessary minimum total width for attaining the required rate:
\begin{equation}
 \sigma\times\Br\le \frac{C_{\gamma\gamma}\Gamma_{\rm tot}}{4},
 \qquad
 \frac{\Gamma_{\min}}{\MH} =
 \frac{4(\sigma\times\Br)_{\min}}{C_{\gamma\gamma}\MH}
 = \frac{2S_{\min}\Gamma_{\gamma\gamma}^{\rm ref}}
          {\mathcal L\epsilon_2\sigma_{\rm gen}\MH}
 .
 \label{eq:width_bound}
\end{equation}
For the fixed 2D selection, the last equality follows from eq.~\eqref{eq:rate} and the reference branching fractions, which give $(\sigma\times\Br)_{\rm ref}=\sigma_H^{\rm ref}/2$.

For the nominal background model, the minimum relative width $\Gamma_{\min}/\MH$ required by this bound ranges from $6.98\%$ to $352\%$, with a median of $26.8\%$, under the Asimov criterion, and from $7.76\%$ to $467\%$, with a median of $28.5\%$, under the exact Poisson criterion. It reaches or exceeds unity at 23 and 27 mass hypotheses, respectively. 
These width ratios are obtained within the reference on-shell normalization and should not be interpreted as predictions for broad resonances.

For relative-width requirements of $1\%$ and $5\%$, none of the 143 mass hypotheses satisfies the necessary rate condition for the nominal background model or when the condition is required to hold in all eleven background scenarios, under either statistical criterion. For a relative-width requirement of $10\%$, the corresponding numbers are 28 and 20 under the nominal Asimov and exact Poisson criteria, respectively, and 21 and 7 when the condition must hold in all eleven background scenarios. 
The bound provides only a necessary condition on the resonance width. Assessing the reach in a specific model also requires consideration of additional decay modes, finite-width effects, signal acceptance and the validity of the effective interactions.

To illustrate the dependence of the cascade cross section on the resonance line shape, we examine two complete LHE samples at $(\MH,\MX)=(1000,100)$ and $(1000,900)\GeV$, each containing $10^5$ events. The fractions of generated events outside a diagnostic interval of $\pm15\Gamma_H$ around the resonance mass are $2.11\%$ and $23.4\%$, respectively. The corresponding fractions of selected signal weight outside this interval are $0.874\%$ and $1.79\%$. 
Contributions outside this interval account for approximately $73.6\%$ of the difference between the two generated cascade cross sections.
This kinematic study illustrates the impact of contributions away from the resonance pole and does not justify extrapolating the fixed-template normalization to arbitrary resonance line shapes.

\section{Signal efficiencies and conditional background retention}
\label{app:efficiencies}

Table~\ref{tab:full_efficiencies} presents the cumulative signal efficiencies and conditional background efficiencies for all 143 kinematically allowed mass hypotheses. For each hypothesis, the 1D results correspond to the best eligible recoil-mass window selected using the exact Poisson criterion, while the 2D results correspond to the fixed elliptical region determined using the Asimov criterion. The efficiency definitions follow section~\ref{sec:rates}, with representative examples given in table~\ref{tab:cutflow}.

\begingroup
\footnotesize
\setlength{\tabcolsep}{2.85pt}
\renewcommand{\arraystretch}{1.07}
\begin{longtable}{@{}rl*{11}{r}@{}}
 \caption{Cumulative signal efficiencies and conditional background efficiencies in percent. The columns correspond to the resonance mass $\MH$ and the row groups to the invisible-system mass $\MX$, both in GeV. 
 The signal efficiencies are normalized to the generated sum of signal weights, while the conditional background efficiencies are normalized to the full nominal background yield ($B_{\mathrm{nom}}=86$) over $0\le\Mrec<1000\GeV$.
 Dashes indicate kinematically forbidden mass hypotheses for the on-shell two-body decay. All values are given to three significant figures.}
 \label{tab:full_efficiencies} \\
 \toprule
 $\MX$ & Efficiency & 500 & 550 & 600 & 650 & 700 & 750 & 800 & 850 & 900 & 950 & 1000 \\
 \midrule
 \endfirsthead
 \multicolumn{13}{@{}l}{Table~\thetable\ continued. Efficiencies in percent, masses in GeV.} \\
 \multicolumn{13}{@{}l}{Signal: generated weights. Background: total nominal yield for $0\le\Mrec<1000\GeV$.} \\
 \toprule
 $\MX$ & Efficiency & 500 & 550 & 600 & 650 & 700 & 750 & 800 & 850 & 900 & 950 & 1000 \\
 \midrule
 \endhead
 \midrule
 \multicolumn{13}{r@{}}{Continued on the next page} \\
 \endfoot
 \bottomrule
 \endlastfoot
\multirow{5}{*}{50} & $\es{pre}$ & 1.33 & 2.38 & 3.26 & 3.84 & 3.75 & 3.23 & 2.67 & 1.94 & 1.34 & 0.710 & 0.277 \\*
 & $\es{1D}$ & 0.340 & 0.587 & 0.701 & 0.800 & 0.744 & 0.617 & 0.479 & 0.352 & 0.246 & 0.120 & 0.0483 \\*
 & $\es{2D}$ & 0.966 & 1.51 & 2.36 & 2.84 & 2.88 & 2.46 & 2.04 & 1.49 & 1.04 & 0.472 & 0.173 \\*
 & $\ebc{1D}$ & 1.34 & 1.34 & 1.34 & 1.34 & 1.34 & 1.34 & 1.34 & 1.93 & 1.34 & 1.34 & 0.945 \\*
 & $\ebc{2D}$ & 1.66 & 1.47 & 2.75 & 2.94 & 2.90 & 2.21 & 1.65 & 1.15 & 0.643 & 0.271 & 0.128 \\
\addlinespace[1.7pt]
\multirow{5}{*}{100} & $\es{pre}$ & 1.48 & 2.63 & 3.64 & 4.27 & 4.14 & 3.53 & 2.86 & 2.16 & 1.43 & 0.802 & 0.333 \\*
 & $\es{1D}$ & 0.364 & 0.651 & 0.709 & 0.845 & 0.855 & 0.613 & 0.494 & 0.407 & 0.244 & 0.119 & 0.0615 \\*
 & $\es{2D}$ & 0.984 & 1.88 & 2.79 & 3.05 & 3.08 & 2.64 & 2.16 & 1.69 & 1.03 & 0.582 & 0.196 \\*
 & $\ebc{1D}$ & 1.34 & 1.93 & 1.34 & 1.34 & 1.93 & 1.34 & 1.34 & 1.93 & 1.34 & 0.945 & 1.34 \\*
 & $\ebc{2D}$ & 1.27 & 2.25 & 3.61 & 3.05 & 2.58 & 2.42 & 1.61 & 1.19 & 0.626 & 0.347 & 0.115 \\
\addlinespace[1.7pt]
\multirow{5}{*}{150} & $\es{pre}$ & 1.60 & 2.98 & 4.13 & 4.91 & 4.87 & 4.19 & 3.35 & 2.50 & 1.65 & 0.914 & 0.402 \\*
 & $\es{1D}$ & 0.462 & 0.744 & 0.903 & 1.04 & 0.877 & 0.814 & 0.603 & 0.376 & 0.273 & 0.155 & 0.0752 \\*
 & $\es{2D}$ & 1.17 & 2.08 & 2.99 & 3.63 & 3.66 & 3.25 & 2.68 & 2.01 & 1.25 & 0.725 & 0.255 \\*
 & $\ebc{1D}$ & 1.93 & 1.93 & 1.93 & 1.93 & 1.34 & 1.93 & 1.93 & 1.34 & 1.34 & 1.34 & 1.34 \\*
 & $\ebc{2D}$ & 1.82 & 2.58 & 3.29 & 3.71 & 2.99 & 2.66 & 2.11 & 1.43 & 0.804 & 0.472 & 0.123 \\
\addlinespace[1.7pt]
\multirow{5}{*}{200} & $\es{pre}$ & 1.68 & 3.28 & 4.67 & 5.60 & 5.69 & 4.97 & 3.94 & 2.95 & 1.98 & 1.14 & 0.510 \\*
 & $\es{1D}$ & 0.546 & 0.894 & 1.10 & 1.28 & 1.13 & 0.883 & 0.675 & 0.491 & 0.341 & 0.177 & 0.0761 \\*
 & $\es{2D}$ & 1.33 & 2.35 & 3.26 & 3.97 & 4.29 & 3.88 & 2.97 & 2.26 & 1.54 & 0.882 & 0.394 \\*
 & $\ebc{1D}$ & 3.70 & 3.70 & 3.70 & 3.70 & 1.93 & 1.93 & 1.93 & 1.93 & 1.93 & 1.34 & 0.945 \\*
 & $\ebc{2D}$ & 2.22 & 2.92 & 3.92 & 3.75 & 3.42 & 3.13 & 2.05 & 1.37 & 0.935 & 0.476 & 0.267 \\
\addlinespace[1.7pt]
\multirow{5}{*}{250} & $\es{pre}$ & 1.74 & 3.37 & 5.00 & 6.24 & 6.51 & 5.71 & 4.58 & 3.49 & 2.39 & 1.43 & 0.644 \\*
 & $\es{1D}$ & 0.608 & 0.933 & 1.15 & 1.35 & 1.39 & 1.10 & 0.858 & 0.612 & 0.384 & 0.277 & 0.115 \\*
 & $\es{2D}$ & 1.13 & 2.39 & 3.54 & 4.49 & 4.62 & 4.02 & 3.33 & 2.65 & 1.89 & 1.06 & 0.489 \\*
 & $\ebc{1D}$ & 3.32 & 3.32 & 3.70 & 3.70 & 3.70 & 3.70 & 3.70 & 3.70 & 1.93 & 3.70 & 1.34 \\*
 & $\ebc{2D}$ & 1.54 & 3.26 & 4.10 & 4.68 & 3.80 & 3.11 & 2.31 & 1.64 & 1.16 & 0.538 & 0.291 \\
\addlinespace[1.7pt]
\multirow{5}{*}{300} & $\es{pre}$ & 1.76 & 3.50 & 5.14 & 6.58 & 6.85 & 6.29 & 5.15 & 3.97 & 2.84 & 1.76 & 0.845 \\*
 & $\es{1D}$ & 0.665 & 1.04 & 1.29 & 1.58 & 1.62 & 1.27 & 0.984 & 0.681 & 0.489 & 0.297 & 0.167 \\*
 & $\es{2D}$ & 1.09 & 2.30 & 3.35 & 4.25 & 4.61 & 4.48 & 3.60 & 2.78 & 2.05 & 1.39 & 0.673 \\*
 & $\ebc{1D}$ & 4.18 & 3.32 & 3.32 & 3.32 & 3.32 & 3.32 & 3.32 & 3.70 & 3.70 & 3.70 & 3.70 \\*
 & $\ebc{2D}$ & 1.35 & 2.69 & 3.66 & 3.94 & 3.96 & 3.81 & 2.62 & 1.79 & 1.18 & 0.799 & 0.401 \\
\addlinespace[1.7pt]
\multirow{5}{*}{350} & $\es{pre}$ & 1.73 & 3.46 & 5.28 & 6.66 & 7.12 & 6.71 & 5.55 & 4.48 & 3.16 & 2.04 & 1.05 \\*
 & $\es{1D}$ & 0.605 & 1.12 & 1.53 & 1.84 & 1.77 & 1.53 & 1.11 & 0.775 & 0.581 & 0.366 & 0.189 \\*
 & $\es{2D}$ & 1.10 & 2.01 & 3.04 & 3.99 & 4.18 & 4.10 & 3.63 & 3.09 & 2.25 & 1.53 & 0.755 \\*
 & $\ebc{1D}$ & 4.18 & 4.18 & 4.18 & 4.18 & 4.18 & 4.18 & 4.18 & 3.32 & 4.18 & 3.32 & 3.70 \\*
 & $\ebc{2D}$ & 1.92 & 2.73 & 3.37 & 3.36 & 3.27 & 3.22 & 2.75 & 2.39 & 1.59 & 0.999 & 0.412 \\
\addlinespace[1.7pt]
\multirow{5}{*}{400} & $\es{pre}$ & 1.41 & 3.37 & 5.27 & 6.66 & 7.20 & 6.86 & 5.85 & 4.61 & 3.44 & 2.24 & 1.22 \\*
 & $\es{1D}$ & 0.531 & 1.18 & 1.64 & 1.93 & 1.95 & 1.47 & 1.19 & 0.843 & 0.646 & 0.405 & 0.205 \\*
 & $\es{2D}$ & 1.04 & 2.10 & 3.17 & 4.10 & 4.40 & 4.43 & 3.48 & 2.88 & 2.29 & 1.53 & 0.908 \\*
 & $\ebc{1D}$ & 6.69 & 6.69 & 6.69 & 6.69 & 6.69 & 4.18 & 4.18 & 4.18 & 4.18 & 4.18 & 3.32 \\*
 & $\ebc{2D}$ & 3.52 & 4.50 & 5.39 & 5.41 & 4.54 & 4.45 & 2.74 & 2.19 & 1.64 & 0.997 & 0.750 \\
\addlinespace[1.7pt]
\multirow{5}{*}{450} & $\es{pre}$ & -- & 2.79 & 5.12 & 6.69 & 7.37 & 7.03 & 5.96 & 4.78 & 3.56 & 2.40 & 1.33 \\*
 & $\es{1D}$ & -- & 1.06 & 1.70 & 2.14 & 2.19 & 1.59 & 1.27 & 0.977 & 0.700 & 0.423 & 0.259 \\*
 & $\es{2D}$ & -- & 2.04 & 3.05 & 3.98 & 4.69 & 4.53 & 3.94 & 3.09 & 2.41 & 1.76 & 0.888 \\*
 & $\ebc{1D}$ & -- & 12.2 & 12.2 & 12.2 & 12.2 & 6.69 & 6.69 & 6.69 & 6.69 & 4.18 & 4.18 \\*
 & $\ebc{2D}$ & -- & 6.96 & 6.87 & 7.27 & 6.92 & 5.82 & 4.69 & 2.96 & 2.08 & 1.55 & 0.621 \\
\addlinespace[1.7pt]
\multirow{5}{*}{500} & $\es{pre}$ & -- & -- & 4.19 & 6.36 & 7.12 & 6.91 & 6.00 & 4.95 & 3.64 & 2.41 & 1.44 \\*
 & $\es{1D}$ & -- & -- & 1.49 & 2.16 & 2.21 & 1.69 & 1.35 & 1.06 & 0.780 & 0.453 & 0.289 \\*
 & $\es{2D}$ & -- & -- & 2.87 & 3.89 & 4.43 & 4.40 & 4.21 & 3.45 & 2.52 & 1.65 & 0.970 \\*
 & $\ebc{1D}$ & -- & -- & 15.4 & 15.4 & 15.4 & 12.2 & 12.2 & 12.2 & 12.2 & 6.69 & 6.69 \\*
 & $\ebc{2D}$ & -- & -- & 9.91 & 8.49 & 8.65 & 7.08 & 6.94 & 4.65 & 2.98 & 1.64 & 0.836 \\
\addlinespace[1.7pt]
\multirow{5}{*}{550} & $\es{pre}$ & -- & -- & -- & 5.28 & 6.82 & 6.86 & 6.00 & 4.85 & 3.64 & 2.47 & 1.43 \\*
 & $\es{1D}$ & -- & -- & -- & 1.87 & 2.26 & 1.98 & 1.51 & 1.13 & 0.834 & 0.570 & 0.313 \\*
 & $\es{2D}$ & -- & -- & -- & 3.55 & 3.95 & 4.49 & 3.65 & 3.36 & 2.54 & 1.77 & 1.03 \\*
 & $\ebc{1D}$ & -- & -- & -- & 14.0 & 14.0 & 14.0 & 14.0 & 14.0 & 15.4 & 15.4 & 12.2 \\*
 & $\ebc{2D}$ & -- & -- & -- & 11.9 & 8.38 & 9.64 & 6.35 & 5.59 & 4.00 & 2.43 & 1.42 \\
\addlinespace[1.7pt]
\multirow{5}{*}{600} & $\es{pre}$ & -- & -- & -- & -- & 5.58 & 6.57 & 5.87 & 4.75 & 3.66 & 2.46 & 1.47 \\*
 & $\es{1D}$ & -- & -- & -- & -- & 1.95 & 2.00 & 1.58 & 1.20 & 0.891 & 0.596 & 0.372 \\*
 & $\es{2D}$ & -- & -- & -- & -- & 3.76 & 4.39 & 3.77 & 3.06 & 2.55 & 1.71 & 0.981 \\*
 & $\ebc{1D}$ & -- & -- & -- & -- & 14.4 & 14.4 & 14.4 & 14.0 & 14.0 & 14.0 & 14.0 \\*
 & $\ebc{2D}$ & -- & -- & -- & -- & 11.6 & 10.0 & 7.48 & 5.58 & 4.25 & 2.75 & 1.35 \\
\addlinespace[1.7pt]
\multirow{5}{*}{650} & $\es{pre}$ & -- & -- & -- & -- & -- & 5.13 & 5.56 & 4.72 & 3.63 & 2.46 & 1.43 \\*
 & $\es{1D}$ & -- & -- & -- & -- & -- & 1.57 & 1.53 & 1.18 & 0.843 & 0.520 & 0.369 \\*
 & $\es{2D}$ & -- & -- & -- & -- & -- & 3.81 & 3.36 & 3.09 & 2.42 & 1.62 & 0.982 \\*
 & $\ebc{1D}$ & -- & -- & -- & -- & -- & 7.38 & 7.38 & 7.38 & 7.38 & 7.38 & 14.4 \\*
 & $\ebc{2D}$ & -- & -- & -- & -- & -- & 12.7 & 6.23 & 5.74 & 4.73 & 2.43 & 1.62 \\
\addlinespace[1.7pt]
\multirow{5}{*}{700} & $\es{pre}$ & -- & -- & -- & -- & -- & -- & 4.27 & 4.58 & 3.53 & 2.45 & 1.43 \\*
 & $\es{1D}$ & -- & -- & -- & -- & -- & -- & 1.19 & 1.20 & 0.827 & 0.656 & 0.371 \\*
 & $\es{2D}$ & -- & -- & -- & -- & -- & -- & 2.81 & 2.45 & 2.19 & 1.67 & 1.00 \\*
 & $\ebc{1D}$ & -- & -- & -- & -- & -- & -- & 4.84 & 4.84 & 4.84 & 7.38 & 7.38 \\*
 & $\ebc{2D}$ & -- & -- & -- & -- & -- & -- & 7.36 & 3.77 & 3.62 & 2.65 & 1.99 \\
\addlinespace[1.7pt]
\multirow{5}{*}{750} & $\es{pre}$ & -- & -- & -- & -- & -- & -- & -- & 3.32 & 3.37 & 2.37 & 1.43 \\*
 & $\es{1D}$ & -- & -- & -- & -- & -- & -- & -- & 0.894 & 0.816 & 0.686 & 0.411 \\*
 & $\es{2D}$ & -- & -- & -- & -- & -- & -- & -- & 2.36 & 2.22 & 1.44 & 0.949 \\*
 & $\ebc{1D}$ & -- & -- & -- & -- & -- & -- & -- & 3.88 & 3.88 & 4.84 & 4.84 \\*
 & $\ebc{2D}$ & -- & -- & -- & -- & -- & -- & -- & 6.31 & 3.71 & 2.14 & 1.39 \\
\addlinespace[1.7pt]
\multirow{5}{*}{800} & $\es{pre}$ & -- & -- & -- & -- & -- & -- & -- & -- & 2.43 & 2.30 & 1.36 \\*
 & $\es{1D}$ & -- & -- & -- & -- & -- & -- & -- & -- & 0.668 & 0.673 & 0.404 \\*
 & $\es{2D}$ & -- & -- & -- & -- & -- & -- & -- & -- & 1.83 & 1.54 & 0.829 \\*
 & $\ebc{1D}$ & -- & -- & -- & -- & -- & -- & -- & -- & 3.88 & 3.88 & 3.88 \\*
 & $\ebc{2D}$ & -- & -- & -- & -- & -- & -- & -- & -- & 5.71 & 3.02 & 1.32 \\
\addlinespace[1.7pt]
\multirow{5}{*}{850} & $\es{pre}$ & -- & -- & -- & -- & -- & -- & -- & -- & -- & 1.61 & 1.34 \\*
 & $\es{1D}$ & -- & -- & -- & -- & -- & -- & -- & -- & -- & 0.462 & 0.417 \\*
 & $\es{2D}$ & -- & -- & -- & -- & -- & -- & -- & -- & -- & 1.07 & 0.858 \\*
 & $\ebc{1D}$ & -- & -- & -- & -- & -- & -- & -- & -- & -- & 3.15 & 3.15 \\*
 & $\ebc{2D}$ & -- & -- & -- & -- & -- & -- & -- & -- & -- & 3.35 & 1.98 \\
\addlinespace[1.7pt]
\multirow{5}{*}{900} & $\es{pre}$ & -- & -- & -- & -- & -- & -- & -- & -- & -- & -- & 0.902 \\*
 & $\es{1D}$ & -- & -- & -- & -- & -- & -- & -- & -- & -- & -- & 0.263 \\*
 & $\es{2D}$ & -- & -- & -- & -- & -- & -- & -- & -- & -- & -- & 0.668 \\*
 & $\ebc{1D}$ & -- & -- & -- & -- & -- & -- & -- & -- & -- & -- & 1.37 \\*
 & $\ebc{2D}$ & -- & -- & -- & -- & -- & -- & -- & -- & -- & -- & 3.28 \\
\end{longtable}
\endgroup

\begin{acknowledgments}
\noindent
We thank Jialong Hu for helpful discussions. 
Y.N.M. and Z.K. are supported by the National Natural Science Foundation of China under Grant No. 12205227 and the Fundamental Research Funds for the Central Universities under Grant No. 104972026KFYjc0116.
K.W. is supported by the Excellent Young Talents Program of the Wuhan University of Technology under Grants No. 40122102 and No. 40122103, and the research program of the Wuhan University of Technology under Grant No. 104972025KFYjc0101. 
The simulations and analysis were performed using the computing cluster of the Theoretical Physics Group, Department of Physics, School of Physics and Mechanics, Wuhan University of Technology.
\end{acknowledgments}

\paragraph{Note added.}
Following standard practice in high-energy physics, authors are listed in strict alphabetical order by surname. This ordering should not be interpreted as indicating any ranking of contribution, seniority, or leadership. All authors contributed equally to this work.

\setlength{\bibsep}{1.5pt plus 0.4pt}
\bibliographystyle{JHEP}
\bibliography{biblio}
\end{document}